\documentclass[sigplan,10pt,nonacm]{acmart}
\setcopyright{none}
\hypersetup{keeppdfinfo}
\usepackage{algorithm}
\usepackage[noend]{algpseudocode}
\usepackage{pifont}
\usepackage{booktabs}
\AtBeginEnvironment{thebibliography}{\raggedright}
\usepackage{array}
\usepackage{microtype}
\newcommand{\roundnum}[1]{\mbox{\ding{\numexpr171+#1\relax}}}
\newcommand{\op}[1]{\mathrm{#1}}
\newcommand{\ret}{\textbf{return}\ }
\algrenewcommand\algorithmicindent{1.1em}
\title{ReTempo: Deadline-Aware RAG Serving with Shared Retrieval over Evolving Knowledge Bases}
\author{Xijiang Shen}
\affiliation{\institution{Hunan University}\country{China}}
\email{xjshen@hnu.edu.cn}
\author{Aoli Zhu}
\affiliation{\institution{Hunan University}\country{China}}
\email{zhuaoli@hnu.edu.cn}
\author{Yanbo Tan}
\affiliation{\institution{Shanghai Jiao Tong University}\country{China}}
\email{bayernmunich520@sjtu.edu.cn}
\author{Xiyuan Hu}
\affiliation{\institution{Hunan University}\country{China}}
\email{huxiyuan556@gmail.com}
\author{Huailiang Tan}
\affiliation{\institution{Hunan University}\country{China}}
\email{tanhuailiang@hnu.edu.cn}
\makeatletter
\renewcommand{\@mkauthors}{%
  \setbox\mktitle@bx=\vbox{%
  \hsize=\textwidth\unvbox\mktitle@bx
  \centering\normalfont
  {\large Xijiang Shen\textsuperscript{1}\quad Aoli Zhu\textsuperscript{1}\quad Yanbo Tan\textsuperscript{2}\quad Xiyuan Hu\textsuperscript{1}\quad Huailiang Tan\textsuperscript{1,*}\par}
  \smallskip
  {\normalsize \textsuperscript{1}Hunan University\qquad \textsuperscript{2}Shanghai Jiao Tong University\par}
  \smallskip
  {\small \href{mailto:xjshen@hnu.edu.cn}{xjshen@hnu.edu.cn}\quad \href{mailto:zhuaoli@hnu.edu.cn}{zhuaoli@hnu.edu.cn}\quad \href{mailto:bayernmunich520@sjtu.edu.cn}{bayernmunich520@sjtu.edu.cn}\par
   \href{mailto:huxiyuan556@gmail.com}{huxiyuan556@gmail.com}\quad \textsuperscript{*}\href{mailto:tanhuailiang@hnu.edu.cn}{tanhuailiang@hnu.edu.cn} (corresponding author)\par}
  \medskip}}
\makeatother
\begin{document}
\pagestyle{plain}\raggedbottom
\begin{abstract}
Retrieval-augmented generation (RAG) lets large language models answer questions using a continuously updated knowledge base. Frequent updates and concurrent retrieval strain the system. Requests can share the work of updating and searching the knowledge base, but they still compete for limited inference resources. Sharing this work may therefore have little effect on end-to-end answer latency. We present ReTempo, a deadline-aware RAG serving system that exploits sharing to deliver more complete answers on time. ReTempo divides scans between a CPU and a data processing unit (DPU) by index partition to avoid redundant reads. To schedule updates, it predicts how each document's publication time affects the completion times of the requests that depend on it. For generation admission, it uses rolling-horizon optimization to account for interference among requests and upper-bound pruning to reduce decision overhead. In experiments with a 10-million-vector index, retrieval on physical hardware, and trace replay of model computation, ReTempo achieves end-to-end speedups of up to 16.66$\times$ over LangChain and 17.62$\times$ over RoutIR. Even when LangChain has the same heterogeneous shared retrieval capabilities, ReTempo achieves an average end-to-end speedup of 1.76$\times$ across three generation models and raises the on-time answer rate from 39.9\% to 56.1\%.
\end{abstract}
\maketitle

\section{Introduction}\label{sec:1}

\begin{figure}[tp]
\centering
\includegraphics[width=\linewidth]{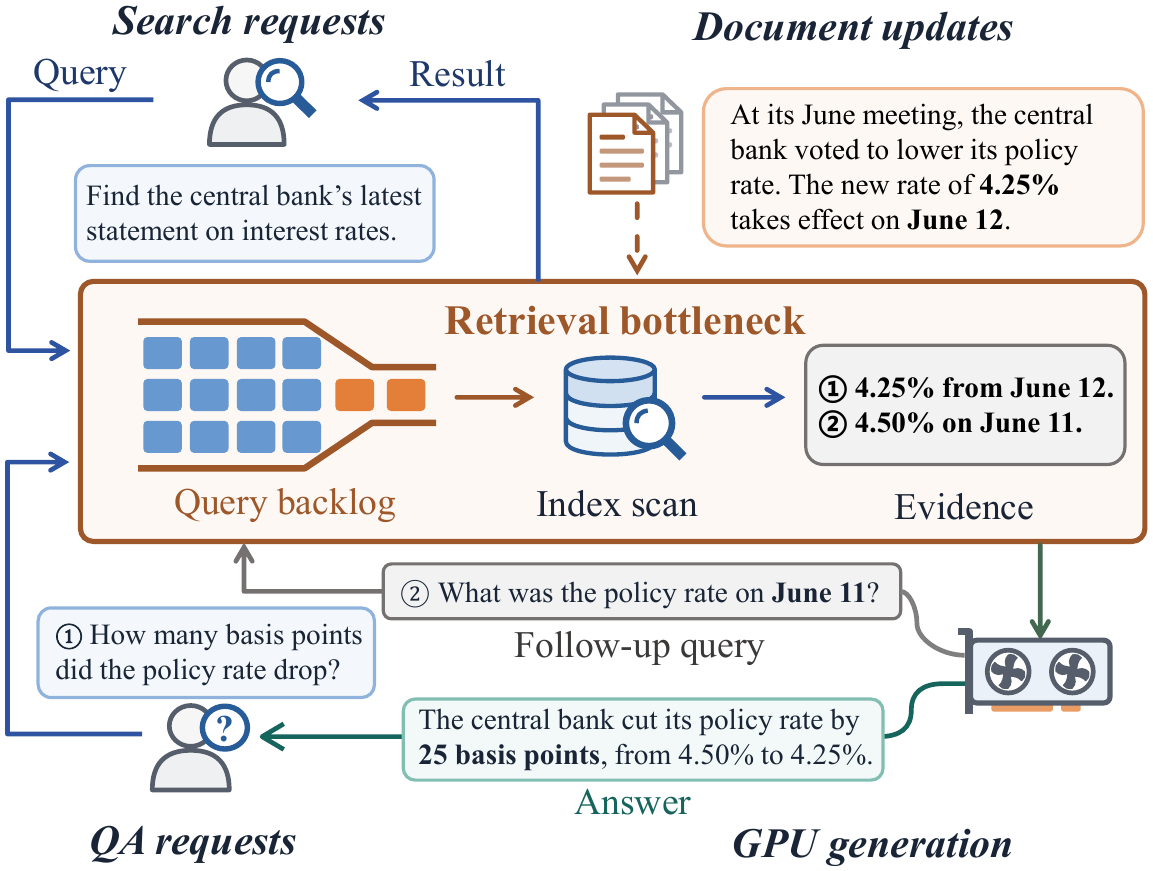}
\caption{The retrieval bottleneck in RAG serving over an evolving knowledge base.~\roundnum{1} and~\roundnum{2} denote the initial and follow-up retrievals for the same QA request, respectively.}
\Description{Search and QA queries, including follow-up retrievals from generation, reach the same index as document updates.}
\label{fig:1}
\end{figure}

Retrieval-augmented generation (RAG) connects large language models (LLMs) to external knowledge bases~\cite{r30}. News question answering (QA), financial analysis, and enterprise knowledge services require continuous document ingestion alongside concurrent search and QA~\cite{r16,r53}. Users may query existing knowledge directly or subscribe to receive answers when new material arrives. As Figure~\ref{fig:1} shows, search and QA requests share limited retrieval resources. A single QA request may also initiate several rounds of retrieval during generation, increasing the load on the retriever. When both workloads peak together, queueing for retrieval alone can consume over 80\% of answer time (\S\ref{sec:5.2}). The system must process updates promptly~\cite{r40,r44} and deliver as many complete answers on time as limited resources allow~\cite{r1}.

Comparing a query against every entry in a large knowledge base is costly, and most entries are irrelevant. An inverted file (IVF) index~\cite{r15,r21} clusters document vectors so that only the most relevant clusters need scanning. Even requests seeking different answers may access overlapping index partitions. Batching these queries lets the system read a partition's vectors once and compute similarities to each query separately~\cite{r25,r39}. In \S\ref{sec:3.2}, index read overlap exceeds 40\% in batches of eight requests even with just one retrieval per request.

Translating sharing into end-to-end gains poses three challenges. First, shared reads reduce redundant accesses, but CPU memory bandwidth still limits large scans~\cite{r17,r18}. Incoming documents compete for that same bandwidth and add to the host I/O load. Second, neither document arrival order~\cite{r37} nor update cost~\cite{r34} captures how much inference work remains for dependent requests. These criteria alone cannot tell us how many answers will meet their deadlines under a given update order. Third, requests still compete for inference resources after retrieval. Admitting new inputs affects the decoding speed of existing requests~\cite{r3,r60}, so each admission decision must account for its impact on multiple completion times.

Our key observation is that requests can share the cost of a task, but how the system handles each request's remaining work determines whether those savings translate into more timely answers. Inserting one document can allow several requests to start retrieval at once. Reading a partition once supplies the vectors needed to compute similarities for several queries. To exploit sharing, the system must schedule work and allocate resources according to their impact on request completion times.

We designed ReTempo, a deadline-aware RAG system for evolving knowledge bases. A data processing unit (DPU) at the network ingress preprocesses documents to reduce PCIe traffic to the host. The DPU also uses its own memory bandwidth to scan part of the index in parallel with the CPU, reducing demand for host memory bandwidth. To preserve shared reads while managing contention between document processing and scans on the DPU, ReTempo organizes retrieval by partition and adjusts batch composition and device assignments based on the partitions accessed by the queries and the current load on each device.

ReTempo also considers how shared work affects request completion times when scheduling updates and admitting inputs for generation. A document's publication time determines when dependent requests can start retrieval and how much time they have left to produce an answer by their deadlines. ReTempo models the dependencies between documents and LLM inference. It chooses an update order based on the cost of each update and the remaining work of each dependent request. Once evidence is ready, ReTempo uses rolling-horizon optimization~\cite{r5} to assess how alternative admission plans affect the completion times of existing requests. It prunes plans using an upper bound on timely completions to reduce decision overhead.

We evaluate ReTempo on a 10-million-vector index across three RAG workflows, three generation models, and three arrival patterns. We run document ingestion, index updates, and retrieval on physical hardware and replay measured traces of model computation. ReTempo achieves the lowest mean answer latency and highest on-time answer rate in every setting of our main experiment, with end-to-end speedups of up to 16.66$\times$ over LangChain and 17.62$\times$ over RoutIR. Even when LangChain uses the same cooperative CPU--DPU retrieval and cross-request read sharing, ReTempo achieves a mean speedup of 1.76$\times$ across models and raises the on-time rate from 39.9\% to 56.1\%.

We make three main contributions.

(1) \textbf{A heterogeneous retrieval architecture for sharing across requests.}
We design a cooperative CPU--DPU retrieval architecture that assigns work by index partition and develop a cost model that distinguishes the cost of shared memory accesses from that of per-query computation.

(2) \textbf{Knowledge update scheduling guided by answer deadlines.}
We model how updating one document affects the completion times of multiple requests and optimize the update order based on how many requests are expected to finish on time under each ordering.

(3) \textbf{Generation admission for complete answers.}
We develop a rolling-horizon algorithm that accounts for interference among requests and derive an upper bound on the number of timely completions from the processing capacity of the inference resources, using it to prune candidate plans and reduce online decision overhead.

\section{Background}\label{sec:2}

\subsection{RAG Serving over Evolving Knowledge Bases}\label{sec:2.1}

RAG retrieves evidence from an external knowledge base to give the LLM context for answering a question~\cite{r14,r23,r30}. Serving involves knowledge updates, vector retrieval, and model inference.

The system decompresses new documents, extracts the text, encodes text chunks into vectors, and indexes them~\cite{r43}. A document's publication time is when all its vectors become searchable.

Search requests return retrieval results directly. QA requests also require generation. An active QA request originates with a user query. A subscription QA request is triggered by an update to information the user follows. When the request depends on several documents, the one with the latest original publication time is the \emph{trigger document}. Retrieval can begin only after all required documents are searchable in the local index.

A QA request may require one or more vector retrievals. HyDE~\cite{r9} first uses an LLM to generate a hypothetical document and retrieves evidence using its embedding. SubQ~\cite{r35} splits a question into subquestions, retrieves evidence for each in parallel, and generates a single answer from the combined evidence. Iterative RAG~\cite{r47,r50} constructs each new query from existing evidence and intermediate outputs. It alternates between retrieval and generation until it produces a complete answer. We use \emph{query} to refer to the input to a single vector retrieval.

Our service level objective (SLO) limits the end-to-end latency of a complete answer. For active QA, timing starts when the first retrieval request arrives. For subscription QA, it starts when the trigger document arrives, so the time spent waiting for publication counts toward the same deadline. In both cases, timing ends when the final generation round finishes. The on-time answer rate is the fraction of all QA requests that meet this deadline.

\begin{figure}[tp]
\centering
\includegraphics[width=.98\linewidth]{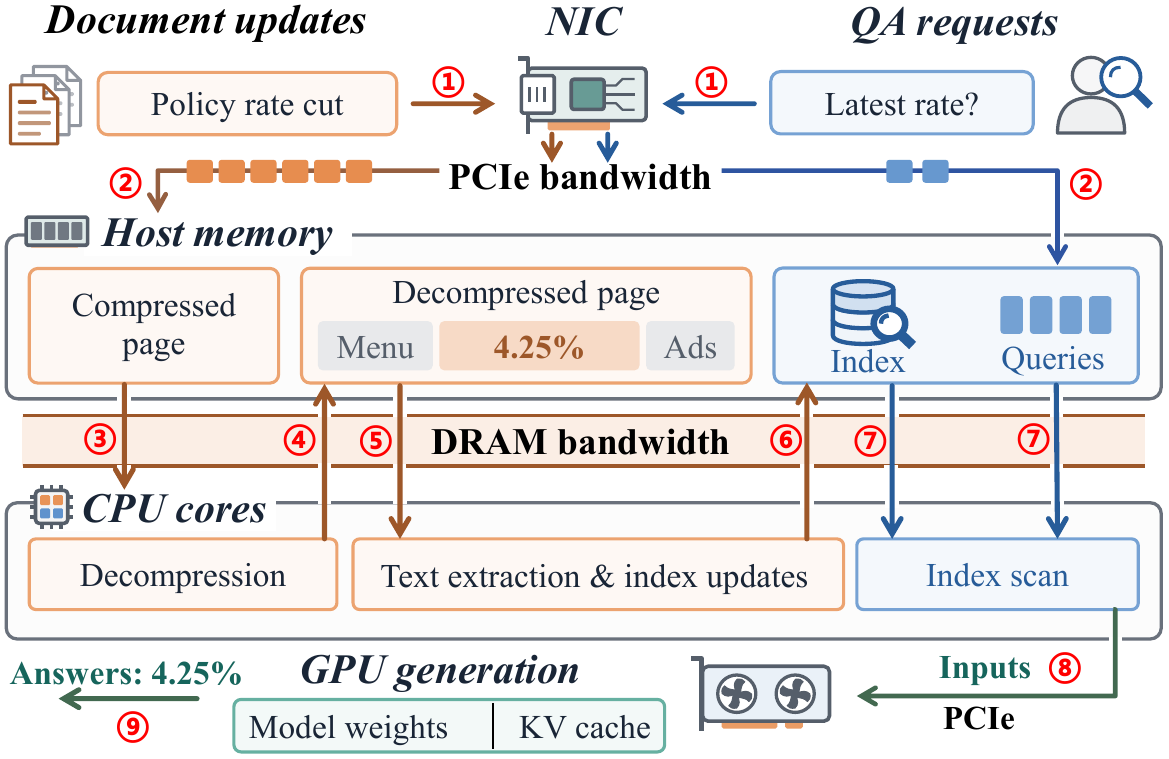}
\caption{Contention between knowledge updates and retrieval in a conventional RAG system.}
\Description{The NIC transfers compressed pages and queries to host memory. Document processing and index scans compete for memory bandwidth.}
\label{fig:2}
\end{figure}

\subsection{Vector Retrieval with Inverted File Indexes}\label{sec:2.2}

An inverted file (IVF) index~\cite{r15,r21} is widely used for approximate nearest neighbor search. It partitions the vector space by clustering. Each cluster has a centroid and an inverted list (index partition) of document vectors and identifiers. For each query, the system finds the nearest centroids, scans the corresponding partitions, and computes vector similarities. It merges candidates across partitions to return the $K$ most similar results (Top-$K$). Because partitions can contain very different numbers of vectors, two queries that probe the same number of partitions can require very different amounts of data and computation.

\subsection{Continuous Batching in LLM Serving}\label{sec:2.3}

The question and evidence form the model input. Prefill processes input tokens and produces the first output token. Decoding generates the rest autoregressively~\cite{r60}. An inference step is one forward pass over a batch of tokens.

Continuous batching~\cite{r58} lets the inference system reorganize the batch at each step, removing completed requests and using the resources they free to admit new inputs. Chunked prefill~\cite{r3} lets an inference step combine prefill for new requests with decoding for existing ones. Each step has limits on both the number of concurrent requests and the number of tokens it can process. \emph{Generation admission} determines which queued inputs join the next batch within these limits.

\section{Motivation}\label{sec:3}

\subsection{Hardware Opportunities for Retrieval Acceleration}\label{sec:3.1}

In news QA, breaking events can trigger concurrent bursts of queries and document updates, intensifying resource contention. Reading large volumes of index data for vector retrieval can saturate memory bandwidth~\cite{r17,r18}.

\begin{figure}[tp]
\centering
\includegraphics[width=.955\linewidth]{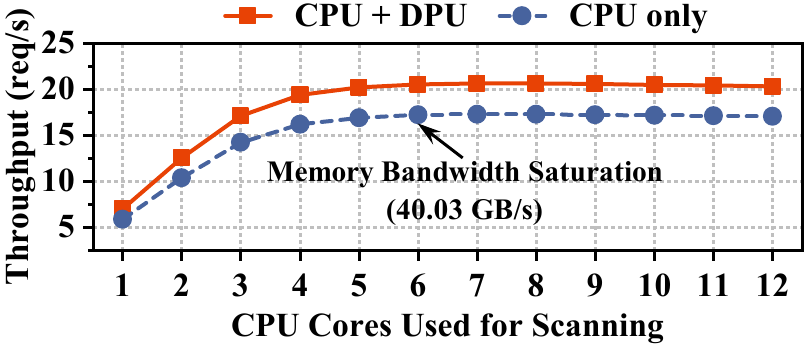}
\caption{Scan throughput versus CPU scan cores. Six cores reach the measured sequential read bandwidth.}
\Description{CPU scan throughput levels off as the number of scan cores increases. Adding a DPU raises scan throughput.}
\label{fig:3}
\end{figure}

GPU acceleration is a common approach to vector retrieval~\cite{r21}. However, large indexes are difficult to keep entirely in GPU memory~\cite{r13,r31}, and even caching part of the index leaves less room for the LLM's key-value (KV) cache. An alternative is to transfer only the partitions needed for each query from the CPU to the GPU. TeleRAG~\cite{r31} finds that the cost of these PCIe transfers can outweigh the savings from parallel computation on the GPU. It predicts and prefetches partitions during the generation phase preceding retrieval. The benefit depends on prediction accuracy and on how much of the transfer can overlap with generation. Search requests typically have no such preceding generation phase.

In Figure~\ref{fig:2}, the NIC receives documents and QA requests~\roundnum{1} and transfers them to host memory~\roundnum{2}, consuming substantial PCIe bandwidth during bursts. During document processing (\roundnum{3}--\roundnum{6}), the host writes and reads parts of the decompressed pages that it eventually discards. This traffic competes with index scans~\roundnum{7} for host memory bandwidth and can even slow the transfer of model inputs to the GPU~\roundnum{8}. Decompression and extraction also consume CPU cycles~\cite{r10}.

A DPU at the network ingress can relieve this contention~\cite{r10,r24}. Its dedicated decompression engine and programmable processors decompress pages and extract the main text. Forwarding only that text and essential control information to the host reduces PCIe traffic and redundant host memory accesses, freeing CPU cycles. With its own memory and processors~\cite{r33}, the DPU can also store a subset of the index partitions locally and scan them in parallel with the CPU. As Figure~\ref{fig:3} shows, once more than four CPU cores participate in scanning, the bottleneck shifts from CPU compute capacity to host memory bandwidth. Using the DPU's additional memory bandwidth raises scan throughput by about 20\% with the same number of CPU scan cores.

Document processing and scans also compete for DPU compute resources. Under identical read and write peaks, gradually increasing the BlueField-2 (BF2) DPU's share of IVF accesses from 0 to 15.66\% increases mean text extraction time per batch by 35.1\%. As the document processing load changes, a fixed split based on each device's scan throughput in isolation can leave one device waiting for the other. The slower device then determines when retrieval finishes. The system must therefore account for both the current load on each device and the cost of the queries in each batch.

\subsection{Data Reuse Opportunities for Index Scans}\label{sec:3.2}

IVF queries with different results can access the same partition. Batching lets the system read its vectors once to compute similarities for multiple queries~\cite{r11,r25,r39}.

To measure opportunities for sharing, we use public retrieval traces for six TeleRAG workflows~\cite{r29,r31} on Natural Questions (NQ), TriviaQA, and HotpotQA~\cite{r22,r26,r56}. Each batch contains eight random questions. Each query scans 128 of 2,048 partitions. Under independent execution, we count each accessed partition once per request, even if multiple branches access it. With sharing, we count it once per batch. The read overlap ratio is the volume of vector data saved by sharing divided by the volume read under independent execution.

In Table~\ref{tab:1}, read overlap ranges from 44.2\% to 50.6\% for the single-retrieval HyDE~\cite{r9} and from 53.5\% to 58.0\% for parallel SubQ. To measure how much of this overlap translates into lower memory traffic and higher throughput, we run SubQ on 2,688 questions drawn equally from the three datasets, using four CPU cores and batches of eight. Extending read sharing from within to across requests cuts main memory reads by 42.7\% (103.3~GB to 59.2~GB) and raises throughput by 40.0\%, with identical Top-10 result sets.

In a cooperative CPU--DPU retrieval architecture, however, assigning work by query can cause different devices to read the same index partition repeatedly.
Although queries can share index reads, each query still requires its own similarity computations.
Organizing scans by index partition preserves opportunities for cross-request read sharing and lets the system balance work between devices by accounting separately for shared memory accesses and per-query computation.

\begin{table}[tp]
\centering
\caption{Cross-request index read overlap (\%) by RAG workflow and dataset.}\label{tab:1}
\small
\setlength{\tabcolsep}{3.5pt}
\begin{tabular*}{\columnwidth}{@{\extracolsep{\fill}}lccc@{}}
\toprule
\textbf{Workflow} & \textbf{NQ} & \textbf{TriviaQA} & \textbf{HotpotQA} \\
\midrule
HyDE~\cite{r9} & 44.2 & 45.2 & 50.6 \\
SubQ~\cite{r35} & 53.5 & 54.4 & 58.0 \\
Iterative~\cite{r29} & 38.5 & 41.3 & 47.2 \\
IterRetGen~\cite{r47} & 46.5 & 51.7 & 57.3 \\
FLARE~\cite{r19} & 36.7 & 28.8 & 43.7 \\
Self-RAG~\cite{r4} & 45.1 & 51.0 & 57.1 \\
\bottomrule
\end{tabular*}
\end{table}

\subsection{Scheduling Opportunities for Timely Answer Delivery}\label{sec:3.3}

Heterogeneous scans and shared reads improve retrieval throughput, but requests differ in deadlines and remaining work. The savings from sharing do not directly determine how many answers arrive on time.

\textbf{Impact of knowledge updates.} A single publication can enable retrieval for several requests at once. Its timing determines how much time each has left for retrieval and generation. Suppose two documents are waiting for publication. Publishing the one with more dependent requests first allows more requests to start retrieval early. Those requests may still have ample time to finish, whereas the requests waiting for the other document may need longer to generate their answers. Publishing the second document first can then yield more on-time answers. The choice depends on the cost of updating each document and on the deadlines and remaining work of its dependent requests.

\textbf{Impact of generation admission.} Even after obtaining evidence, requests compete for limited inference resources. Prefilling newly admitted inputs can lengthen an inference step and slow decoding for existing requests~\cite{r3,r60}. If those requests are close to finishing and their deadlines are near, admitting new inputs immediately may cause them to miss their deadlines. If new requests have time to spare, deferring them briefly may allow both groups to finish on time. Because admission changes subsequent batches and their durations, the scheduler must look ahead several steps to compare plans by predicted request completion times.

\section{Design and Implementation}\label{sec:4}

\begin{figure*}[tp]
\centering
\includegraphics[width=.985\linewidth]{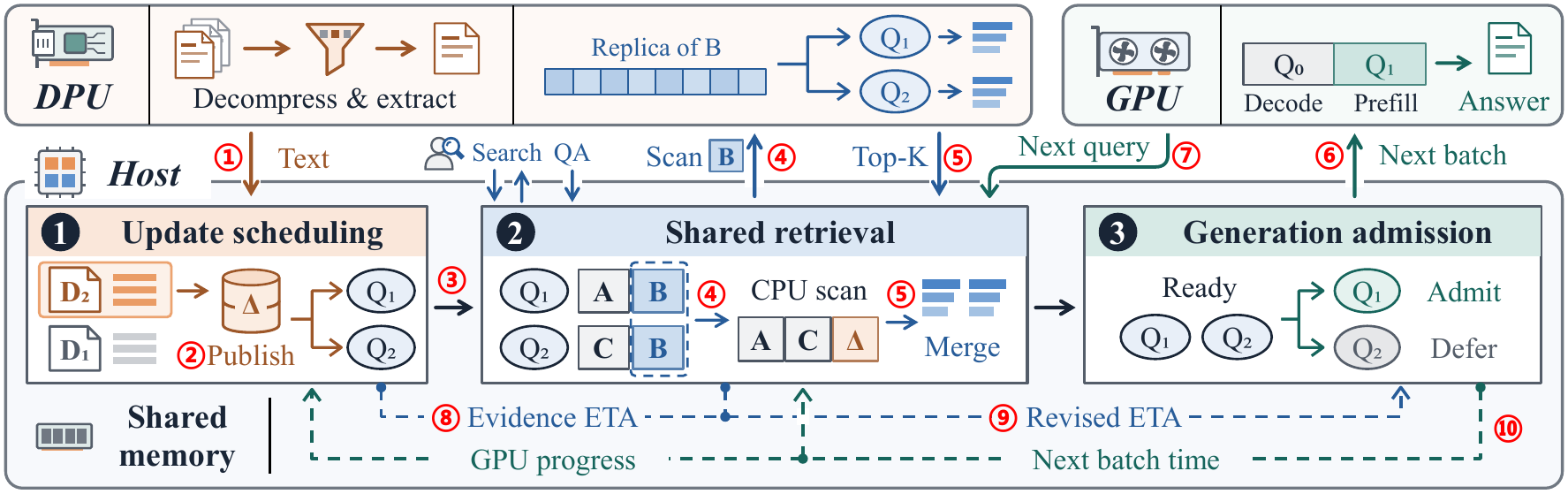}
\caption{ReTempo architecture. Solid arrows show data flows. Dashed arrows show progress information exchanged through shared memory.}
\Description{The host coordinates updates, shared retrieval, and generation admission. The DPU extracts text and scans replicated partitions. The GPU runs inference.}
\label{fig:4}
\end{figure*}

\subsection{System Architecture}\label{sec:4.1}

As Figure~\ref{fig:4} shows, ReTempo's update and retrieval modules share the compute and memory resources of the CPU and the DPU. The inference module uses vLLM~\cite{r27} to run the model on the GPU. The modules exchange progress information through shared host memory to coordinate their scheduling decisions.

\textbf{Knowledge updates.} The DPU decompresses incoming documents and forwards extracted text and essential control data to the host~\roundnum{1}. The update module splits the text into chunks and tracks both the documents awaiting encoding and the subscription requests that depend on them. After each batch of chunks finishes encoding, the scheduler selects the next document to process (\S\ref{sec:4.3}). In Figure~\ref{fig:4}, the scheduler gives $D_2$ priority. Once all its chunks have been encoded, the module inserts its vectors into the incremental index $\Delta$ together~\roundnum{2} and triggers retrieval for $Q_1$ and $Q_2$~\roundnum{3}.

\textbf{Shared retrieval.} Search, active QA, and subscription QA queries can share a batch. The host stores the initial and incremental indexes in full. The DPU replicates selected initial partitions. When the scanner becomes idle, the retrieval module sets its scan budget using the inference module's estimate of when it will select the next batch. Access overlap and the DPU's document processing load guide batching and work assignment (\S\ref{sec:4.2}). In Figure~\ref{fig:4}, the DPU reads B once to compute similarities for both $Q_1$ and $Q_2$ while the CPU scans A, C, and $\Delta$~\roundnum{4}. For each query, the DPU returns its local Top-$K$ results to the host, where the CPU merges them with its own~\roundnum{5}. Search requests return results directly. Once evidence is ready, the system builds model inputs for QA and submits them for inference.

\textbf{Model inference.} The scheduler decides which inputs to admit by estimating how each choice affects other requests' completion times (\S\ref{sec:4.4}). In Figure~\ref{fig:4}, $Q_1$ and $Q_2$ receive evidence together. The scheduler admits only $Q_1$, batching its prefill with decoding for $Q_0$~\roundnum{6} and deferring $Q_2$. Multiround requests retrieve again after each intermediate generation round~\roundnum{7}.

\textbf{Progress sharing.} To anticipate upcoming generation demand, the inference module needs to know when evidence will arrive. When a document enters its last encoding batch, the update module sends the estimated evidence arrival time for dependent requests~\roundnum{8}. The retriever refines that estimate once it has selected a batch and assigned the scans~\roundnum{9}. The inference module reports when it expects to select the next batch and finish the work already scheduled~\roundnum{10}. The update scheduler uses these estimates to predict how long dependent requests will wait for generation after publication. The retriever uses them to adjust its next batch.

\subsection{Heterogeneous Shared Retrieval}\label{sec:4.2}

Once the required partitions are known, an uneven split between devices can offset the gains from parallel scanning. If the CPU alone can finish in time for the next inference batch, scanning faster may not let QA requests start generation any earlier. Leaving the DPU free to process new documents can give later requests earlier access to the knowledge they need. ReTempo splits work by predicted batch cost and available scan time.

Choosing a device independently for each partition would yield exponentially many assignments. To reduce the decision cost, ReTempo randomly permutes the index partitions at initialization and replicates a prefix of that permutation on the DPU. Both devices use the same order, so a single cutoff specifies the assignment for a batch. Of the partitions accessed by that batch, the DPU scans those before the cutoff and the CPU scans the rest. Three preset cutoffs and CPU-only execution give ReTempo four choices per batch. Switching between them requires no index migration.

Each device groups queries by partition~\cite{r25,r39}. A scan thread loads a block of vectors into registers once and computes inner products with each query in the group. It maintains a separate Top-$K$ result set for each query. The CPU uses AVX2 and the DPU uses Arm NEON, processing up to four queries at once per group. The DPU returns only local Top-$K$ results and scores for the CPU to merge.

Under this execution model, the volume of index reads and the amount of similarity computation grow at different rates.
When a new query accesses a partition already in the batch, the amount of similarity computation for that partition increases, but the number of vector clusters to read stays the same.
ReTempo therefore models these two costs separately.
For assignment $p$ and device $d$, let $P_d^p$ denote the set of index partitions the device must scan. If partition $i$ contains $n_i$ vectors and $q_i$ queries in the batch access it, the predicted scan time on that device is
\begin{equation}\label{eq:1}
  T_d^p = \alpha_d + \beta_d \sum_{i\in P_d^p} n_i + \gamma_d \sum_{i\in P_d^p} n_i q_i.
\end{equation}
The first term captures the fixed cost per scan batch, and the other two terms capture the costs of shared memory accesses and similarity computation, respectively.
ReTempo measures scan times offline across batch sizes and work splits and fits the parameters for each device separately using nonnegative least squares.

The DPU prioritizes newly arrived documents, so a scan assigned to it may have to wait for current document processing to finish.
Let $b$ be the predicted wait, and let $c$ and $m$ denote the costs of interdevice communication and result merging, respectively.
Since the CPU and DPU scan in parallel, the predicted execution time for cooperative retrieval is
\begin{equation}\label{eq:2}
  T^p = \max\{T_{\mathrm{CPU}}^p,\ b+c+T_{\mathrm{DPU}}^p\}+m.
\end{equation}

For a CPU-only scan, only the CPU scan time is needed.
The best assignment for a given query batch can change as the document processing load on the DPU varies.

Before scanning, ReTempo uses the cost model to decide whether a batch can accommodate more queries. When the scanner becomes idle, the retrieval module gives priority to ready QA requests and groups all parallel retrieval branches of a request's current round in the initial batch. Search requests wait in arrival order.

With asynchronous scheduling, vLLM may select the next batch before the current inference step ends. For evidence to reach the scheduler in time, ReTempo subtracts the result delivery cost from the time until the predicted selection. This gives the retrieval batch its time budget $W$. If even the fastest assignment cannot get the initial batch ready in time, ReTempo recomputes $W$ using the predicted finish time of the work already scheduled on the GPU. To prevent a larger batch from delaying document publication or leaving searches in the queue too long, ReTempo further caps $W$ by the time until the next expected document publication and the remaining budget of the first search request in the queue.

\begin{figure*}[tp]
\centering
\includegraphics[width=.97\linewidth]{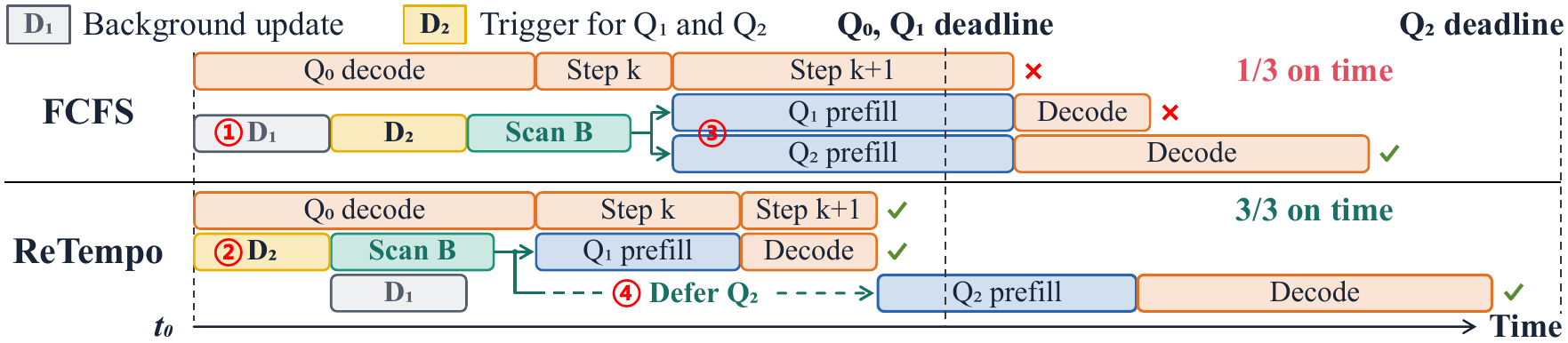}
\caption{FCFS and ReTempo timelines. Steps $k$ and $k+1$ are $Q_0$'s last two decoding steps. \ding{51} indicates an on-time answer and $\times$ a missed deadline.}
\Description{Two timelines show update order and admission choices under FCFS and ReTempo, with the completion status of three requests.}
\label{fig:5}
\end{figure*}

\begin{algorithm}[tp]
\caption{Deadline-Aware Document Scheduling}\label{alg:1}
\small\raggedright
\noindent\textbf{Input:} Pending documents $D$, scan completion time $s$, GPU availability $v_0$, retrieval and delivery cost $\tau$\\
\textbf{Output:} Next batch of text chunks
\begin{algorithmic}[1]
\State $J\gets\op{SelectCandidates}(D)$
\For{\textbf{each} $d\in J$}
  \State $\pi\gets [d]+\op{SortByLatestStart}(J\setminus\{d\})$
  \State $u\gets\op{CumulativeEncodingTimes}(\pi)$
  \State $v\gets v_0$
  \For{\textbf{each} $j\in\pi$}
    \State $r\gets\max(u[j],s)+\tau$
    \For{\textbf{each} $i\in R[j]$}
      \State $v\gets\max(r,v)+f[i]$
      \State $C[i]\gets v+g[i]$
    \EndFor
  \EndFor
  \State $(N[d], L[d])\gets\op{Evaluate}(C,u)$
\EndFor
\State $F\gets\op{FeasibleFirstBatches}(D,J)$
\State \textbf{if} $F=\varnothing$ \textbf{then} \ret $\op{EarliestReservedBatch}(D)$
\State \ret $\op{NextBatch}(\arg\max_{d\in F}(N[d],-L[d]))$
\end{algorithmic}
\end{algorithm}

Once all ready QA requests are in the batch, ReTempo tries to add waiting search requests in arrival order as time permits. For each new query, it visits only the partitions that query probes. Each visit adds similarity computations, but a partition contributes to the vector read count only on its first visit in the batch. ReTempo tracks both quantities separately for the segments defined by the preset cutoffs. A single pass thus updates the predicted execution times of all four assignments. Because the coefficients in Equation~\eqref{eq:1} are nonnegative, adding a query cannot reduce the predicted time of any assignment. ReTempo can stop expanding the batch once all assignments exceed $W$. When the first queued search request reaches its waiting limit, ReTempo resumes batching in arrival order.

Once the batch is set, if the predicted CPU-only scan time is within $W$, ReTempo assigns the entire scan to the CPU so the DPU can continue processing new documents.
Otherwise, the scheduler chooses the assignment with the shortest predicted execution time to minimize the impact of retrieval on subsequent inference.

\subsection{Deadline-Aware Knowledge Update Scheduling}\label{sec:4.3}

ReTempo encodes documents in batches of text chunks. Once all chunks of a document have been encoded, it inserts their vectors into the index together. After each batch, ReTempo can reconsider which document to process next. It compares the choices by predicting how each update order affects the completion times of dependent requests.

ReTempo estimates each document's remaining encoding time from its number of unencoded chunks and the measured cost of encoding a chunk. It then sums these times in the proposed update order. Document encoding and index scanning can overlap. A dependent request can start retrieval only when its document has been encoded and the scanner is free. Let $u_j$ be the predicted time when encoding of document $j$ finishes, $s$ the time the scanner becomes available, and $\tau$ the estimated time for retrieval and result delivery. ReTempo therefore predicts that requests depending on document $j$ will receive evidence at $r_j=\max\{u_j,s\}+\tau$. If the scanner is still processing the previous batch, finishing encoding earlier may not make evidence available any sooner.

Because requests that depend on the same document still require separate model inference, ReTempo adds their prefill costs in sequence but allows their decoding phases to overlap.
Let $v$ be the time at which the inference module is expected to finish prefilling earlier inputs, and for request $i$, let $f_i$ and $g_i$ denote its predicted prefill and decode times, respectively. The predicted answer completion time of the $k$th request associated with the document is
\begin{equation}\label{eq:3}
  C_k = \max\{r_j,v\}+\sum_{i=1}^{k} f_i +g_k.
\end{equation}

For predictions involving the next document, ReTempo sets $v$ to the time at which prefill for the current group of requests is expected to finish.
This accounts for the cost of encoding each document only once while reflecting the extra inference load from publishing that document first in the predicted completion times of subsequent requests.

Using this model, ReTempo selects the document for the next encoding batch as shown in Algorithm~\ref{alg:1}.
To reduce online decision overhead, ReTempo subtracts the estimated time for retrieval, result delivery, and generation from each dependent request's answer deadline and takes the earliest resulting time as the trigger document's estimated publication deadline.
Subtracting the document's remaining encoding time yields its latest encoding start time.
The candidate set $J$ retains the document currently given priority and the earliest arriving background update. ReTempo fills the remaining slots with other trigger documents in increasing order of latest start time.

ReTempo considers encoding each candidate first in turn and orders the remaining documents by latest start time (\hyperref[alg:1]{lines~2--3}).
For each ordering, ReTempo predicts the completion time of every request in the set $R_j$ associated with each document (\hyperref[alg:1]{lines~4--10}).
Thus, even if publishing a document first lets more requests start retrieval early, the evaluation also accounts for the delays imposed on other requests.

ReTempo favors the plan with the largest predicted number $N$ of requests that finish on time.
Among plans with the same $N$, it chooses the one with the lowest tardiness cost $L$, where $L$ is the sum of the squared predicted publication tardiness of each candidate document and the squared predicted answer tardiness of each dependent request.
To keep later arrivals from repeatedly delaying trigger documents that have already missed their estimated publication deadlines, ReTempo uses the encoding backlog and time remaining to reserve enough capacity to finish encoding those documents and rules out choices that violate this constraint (\hyperref[alg:1]{lines~12--13}).
ReTempo executes only the next encoding batch of the selected document, then makes a new decision using the latest retrieval and inference progress.
In Figure~\ref{fig:5}, first-come, first-served (FCFS) processes the earlier arrival $D_1$ first~\roundnum{1}. ReTempo publishes the trigger document $D_2$ first~\roundnum{2} and shares a scan of partition B between $Q_1$ and $Q_2$ while processing $D_1$, making both requests eligible for batch selection one inference step earlier.

\begin{algorithm}[tp]
\caption{Admission with Upper-Bound Pruning}\label{alg:2}
\small\raggedright
\noindent\textbf{Input:} Inference state $\Omega$, simulation budget $K$\\
\textbf{Output:} Newly admitted requests
\begin{algorithmic}[1]
\State $(A,a_0)\gets\op{CandidatePlans}(\Omega)$
\State \textbf{if} $|A|=1$ \textbf{then} \ret $\op{CheckProgress}(a_0,\Omega)$
\State $a^*\gets a_0$
\State $s^*\gets\op{Rollout}(a_0,\Omega)$
\State $(U_0,B_0)\gets\op{Bound}(\Omega)$
\State \textbf{if} $(U_0,-B_0)\le s^*$ \textbf{then} \ret $\op{CheckProgress}(a^*,\Omega)$
\State $Q\gets\varnothing,\ k\gets 1$
\For{\textbf{each} $a\in A\setminus\{a_0\}$}
  \State $\Omega'\gets\op{SimulateStep}(a,\Omega)$
  \State $(U,B)\gets\op{Bound}(\Omega')$
  \State $b\gets(\min(U_0,U),-\max(B_0,B))$
  \State \textbf{if} $b>s^*$ \textbf{then} $Q.\op{insert}(a,b)$
\EndFor
\While{$Q\ne\varnothing$ \textbf{and} $k<K$}
  \State $(a,b)\gets Q.\op{popMax}()$
  \State \textbf{if} $b\le s^*$ \textbf{then break}
  \State $s\gets\op{Rollout}(a,\Omega),\ k\gets k+1$
  \State \textbf{if} $s>s^*$ \textbf{then} $(a^*,s^*)\gets(a,s)$
\EndWhile
\State \ret $\op{CheckProgress}(a^*,\Omega)$
\end{algorithmic}
\end{algorithm}

\subsection{Generation Admission}\label{sec:4.4}

For a request in the decode phase, the remaining output length determines how many more inference steps it needs, whereas the duration of each step depends on the computation required by the entire batch.
In Figure~\ref{fig:5}, FCFS admits $Q_1$ and $Q_2$ together at step $k+1$~\roundnum{3}. Prefilling both new inputs prolongs the last decode step of $Q_0$, and both $Q_0$ and $Q_1$ miss their deadlines.
ReTempo admits only $Q_1$ at step $k$ and defers $Q_2$, which has a later answer deadline~\roundnum{4}, allowing all three requests to finish on time.
ReTempo uses rolling-horizon optimization~\cite{r5} to simulate how subsequent inference batches evolve under different admission plans and select a plan that lets more requests finish on time.

For multiround QA, ReTempo obtains the current round's deadline $d_i$ by subtracting the estimated retrieval and generation times of all subsequent rounds from the final answer deadline. At each batch selection, ReTempo uses the time remaining until each running request's deadline and its predicted generation cost to estimate how much additional prefill the batch can accommodate. Within this budget, plan $a_0$ favors short inputs likely to finish on time. To explore other admission orders, ReTempo retains these inputs as candidates and adds other ready inputs based on their latest start times. It then tests combinations that satisfy the limits on concurrency and tokens per step. With requests running, it can also defer all new inputs.

In simulation, every plan retains all running requests and varies only the new inputs admitted in the first inference step.
From the second step onward, ReTempo uses the same batching rule that produced the initial plan, looks up the previously measured execution time for the number of tokens processed at each step, and updates the remaining work of each request.
For requests still awaiting retrieval results, ReTempo adds them to the simulated waiting queue at the evidence availability times predicted by the update and retrieval modules. This lets the evaluation account for how the current decision affects requests that will soon receive evidence.

ReTempo continues the simulation until every request under evaluation finishes generation for the current round, yielding a predicted completion time $C_i$ for each request.
As in update scheduling, ReTempo first compares the predicted number $N$ of on-time completions and breaks ties in favor of the plan with the lower tardiness cost $L$.
The score of plan $a$ is
\begin{equation}\label{eq:4}
  S(a)=(N_a,-L_a),
\end{equation}
where
\begin{equation}\label{eq:5}
  N_a=\sum_i \mathbb{I}(C_i\le d_i), \quad L_a=\sqrt{\sum_i \max(0,C_i-d_i)^2}.
\end{equation}

The cost of full simulation grows with the number of candidate plans and the remaining output lengths. After one step, some plans cannot yield more on-time completions than the best known plan even with full use of the remaining inference capacity. A plan that ties on this count can still improve the score by reducing tardiness. ReTempo therefore uses inference capacity to bound each plan's score and prunes only plans that cannot improve on the best score so far (Algorithm~\ref{alg:2}).

To bound the number of on-time completions, suppose that the first simulated inference step ends at time $t$, request $i$ still needs to generate $n_i$ tokens, and the minimum duration of a decode step is $g$.
Because successive output tokens depend on one another autoregressively, for the request to finish on time, its next token must be generated no later than
\begin{equation}\label{eq:6}
  \delta_i = d_i-(n_i-1)g.
\end{equation}

For request $i$, let $p_i$ be the number of input tokens it must still process before producing its next token, with $p_i=1$ for requests already decoding.
ReTempo first uses each request's predicted ready time and minimum execution time with exclusive use of the GPU to rule out requests that cannot finish on time even in isolation. It uses their unavoidable tardiness to compute a lower bound $B$ on total tardiness.

\begin{table}[tp]
\centering
\caption{Datasets used for each workload.}\label{tab:2}
\small
\setlength{\tabcolsep}{1pt}
\begin{tabular*}{\columnwidth}{@{\extracolsep{\fill}}l>{\raggedright\arraybackslash}p{.625\columnwidth}@{}}
\toprule
\textbf{Workload} & \textbf{Dataset} \\
\midrule
Search & 2WikiMultihopQA~\cite{r12}, TriviaQA~\cite{r22},
MultiHop-RAG~\cite{r48} \\
Active QA & NQ~\cite{r26}, TriviaQA~\cite{r22}, HotpotQA~\cite{r56} \\
Subscription QA & MultiHop-RAG~\cite{r48} \\
Knowledge Update & MultiHop-RAG~\cite{r48}, CC-News~\cite{r8} \\
\bottomrule
\end{tabular*}
\end{table}

\begin{figure}[tp]
\centering
\includegraphics[width=.95\linewidth]{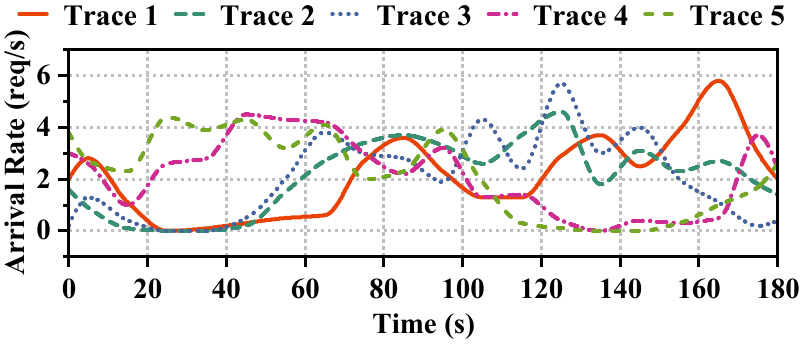}
\caption{Request arrivals in five RAGPulse trace segments at the reference load.}
\Description{Five request arrival traces for the reference workload.}
\label{fig:6}
\end{figure}

Even if each remaining request can finish on time in isolation, their aggregate demand may still exceed what the GPU can process in the available time.
Let $q$ be the maximum number of concurrent sequences. Using measured execution times for different batches, ReTempo precomputes the minimum time $F_q(x)$ required to process $x$ tokens, assuming that the capacity of each step can be divided freely among requests.
If all requests in a set $I$ can finish on time, then for any deadline $z$ we must have
\begin{equation}\label{eq:7}
  F_q\!\left(\sum_{i\in I:\,\delta_i\le z}p_i\right) \le z-t.
\end{equation}

\begin{figure*}[tp]
\centering
\includegraphics[width=.98\linewidth]{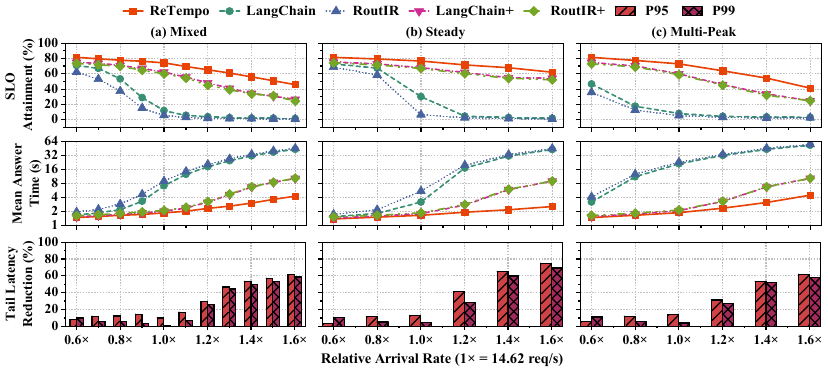}
\caption{End-to-end performance by arrival pattern. Mean answer latency uses a logarithmic scale. P95 and P99 reductions are relative to the lowest value of each metric among the four baselines in the same setting.}
\Description{On-time answer rate, mean latency, and reductions in tail latency as load increases under Mixed, Steady, and Multi-Peak arrivals.}
\label{fig:7}
\end{figure*}

ReTempo adds requests to $I$ in increasing order of $\delta_i$.
Whenever the constraint is violated, ReTempo removes the request with the most input tokens remaining, preserving as much capacity as possible for subsequent requests~\cite{r42}.
Adding the number of retained requests to the number that already finished on time in the first step gives an upper bound $U$ on the number of on-time completions.

Thus, $(U,-B)$ is an upper bound on the score of an admission plan. ReTempo first simulates the initial plan in full and uses the current inference state to compute a score bound common to all plans (\hyperref[alg:2]{lines~3--6}). For each alternative, it simulates only the first step and tightens the bound based on the remaining work (\hyperref[alg:2]{lines~8--12}). ReTempo then runs full simulations in descending order of the plans' upper bounds. It stops when no remaining plan can beat the best score so far or when it reaches the limit on full simulations (\hyperref[alg:2]{lines~13--17}). We cap full simulations at four (\S\ref{sec:5.5}).

To prevent repeated deferral of an overdue request, ReTempo also limits the total number of input tokens from requests with later deadlines that can be admitted ahead of it.
A multiround request shares this limit across rounds. If the chosen plan violates the limit, ReTempo gives priority to overdue requests in deadline order.
The inference module executes only the final admission decision for the current step and revisits the decision at the next batch selection using the latest execution progress.

\begin{table}[tp]
\centering
\caption{Retrieval and scheduling mechanisms.}\label{tab:3}
\small
\setlength{\tabcolsep}{2.5pt}
\begin{tabular*}{\columnwidth}{@{\extracolsep{\fill}}lccc@{}}
\toprule
\textbf{System} & \shortstack{\textbf{Query}\\\textbf{Batching}} & \shortstack{\textbf{CPU-DPU}\\\textbf{Backend}} & \shortstack{\textbf{Joint}\\\textbf{Scheduling}} \\
\midrule
LangChain~\cite{r28} & Ready & -- & -- \\
RoutIR~\cite{r55} & Timed & -- & -- \\
LangChain+ & Ready & \ding{51} & -- \\
RoutIR+ & Timed & \ding{51} & -- \\
\textbf{ReTempo} & Adaptive & \ding{51} & \ding{51} \\
\bottomrule
\end{tabular*}
\end{table}

\section{Evaluation}\label{sec:5}

\subsection{Experimental Setup}\label{sec:5.1}

\textbf{Testbed.} Our server has a Xeon Platinum 8171M processor, an eight-core BlueField-2 (BF2) DPU, and an RTX 3090 GPU with 24~GB of memory. A separate host emulates external data sources by streaming compressed documents over 25~Gb/s Ethernet. The server issues search and active QA requests locally according to their arrival traces. We give all systems the same hardware budget and dedicate four physical CPU cores to index scans by default.

We augment the corpus with Wikipedia~\cite{r23}, encode it with E5-small-v2~\cite{r52}, and build a Faiss IVF-Flat index~\cite{r21} of 10 million 384-dimensional vectors. Each query probes 640 of 4,096 partitions and returns the Top-10 results. Recall@10 exceeds 99\% against exact search on held-out queries. The host stores the full initial index (15.45~GB) and an incremental index for new documents. Systems with heterogeneous retrieval also replicate a subset of the initial partitions (2.67~GB) on the DPU.

\textbf{Serving workload.} Table~\ref{tab:2} lists our datasets. To study how contention for retrieval resources affects QA, we hold the QA and update workloads fixed and use measured index scan costs to choose the number of search requests. This lets us cover conditions ranging from ample retrieval capacity to overload. Search and QA account for about 76\% and 24\% of requests, respectively.

For active requests, we select 128 questions from each of the three datasets and replay the public workflow traces from TeleRAG~\cite{r29,r31} starting at the first retrieval.
By default, 75\% of active requests use HyDE~\cite{r9}. We split the rest equally between SubQ~\cite{r35} and three-round iterative RAG~\cite{r47}.
We further examine how the workflow mix affects performance in \S\ref{sec:5.3}.
For subscription requests, we identify trigger documents from the evidence annotations and document publication times in the dataset.

\begin{figure*}[tp]
\centering
\includegraphics[width=.985\linewidth]{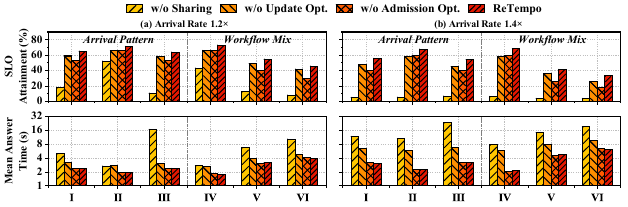}
\caption{Ablation results for six configurations (\S\ref{sec:5.3}). Mean latency uses a log scale.}
\Description{The complete system and three ablations at two arrival rates, grouped by arrival pattern and workflow mix.}
\label{fig:8}
\end{figure*}

\textbf{Arrival patterns.}
We select the five segments of RAGPulse~\cite{r53} arrival traces shown in Figure~\ref{fig:6} and construct three workload patterns based on the arrivals of search and active QA requests.

\emph{Mixed.} Active QA requests retain the original arrival pattern, and search requests follow a Poisson process.

\emph{Steady.} The two request types follow independent Poisson processes.

\emph{Multi-Peak.} Active QA requests retain the original arrival pattern. We adjust search request arrival times so the two types of traffic peak together.

All three patterns use the same document update trace. We set the arrival times of trigger documents by uniformly scaling the intervals between their original publication times. At the reference load (1$\times$), a full segment spans 180~s and averages 14.62~req/s. We scale request and update interarrival times by the same factor to vary load from 0.6$\times$ to 1.6$\times$.

\textbf{Models and execution.} Our default generation model is Qwen2.5-7B-Instruct~\cite{r45}. In \S\ref{sec:5.4.1}, we also evaluate Llama 3-8B-Instruct~\cite{r38} and Llama 2-7B-Chat~\cite{r49}. We enable continuous batching, chunked prefill, and asynchronous scheduling in vLLM~\cite{r27,r51}. With the default model's tokenizer, 99.7\% of the reference answers for active QA contain at most 16 tokens. We therefore set the generation budget for active QA to 16 tokens per round. Subscription requests receive a budget of 16 or 48 tokens depending on evidence depth. Following Vidur~\cite{r2}, we replay measured traces only for the computation involved in document encoding and LLM generation. All other operations, including retrieval and inference scheduling, run on physical hardware.

\textbf{Baselines.} We use LangChain~\cite{r6} and RoutIR~\cite{r55} and build enhanced versions of both to isolate scheduling gains with equal retrieval capabilities (Table~\ref{tab:3}).

LangChain and RoutIR use LangChain to orchestrate RAG workflows, preprocess documents on the CPU, and run vector retrieval with Faiss. LangChain submits ready queries immediately (Ready). RoutIR uses its native batcher to collect ready queries within its default time window~\cite{r55} (Timed). LangChain+ and RoutIR+ use the same heterogeneous CPU--DPU retrieval backend as ReTempo while retaining their respective query batching policies. All four baselines process updates in arrival order and use the default vLLM admission policy. ReTempo adapts query batches and the scan split to the current load on each device (Adaptive) and coordinates updates and generation admission based on each request's remaining work.

\textbf{Metrics.} We report mean, P95, and P99 end-to-end latency for complete answers, along with the on-time answer rate. Single-round and three-round iterative QA have time limits of 2~s and 3~s, respectively (\S\ref{sec:2.1}). We run every system on the same five trace segments. We compute each metric separately for each segment and report the arithmetic mean of the five values.

\subsection{Overall Performance}\label{sec:5.2}

Figure~\ref{fig:7} compares the end-to-end performance of the five systems across request arrival patterns and rates.
ReTempo achieves the highest on-time answer rate and the lowest answer latency in every setting.
Its advantage grows as the request arrival rate increases.
Under Steady at 1.6$\times$ load, ReTempo achieves end-to-end speedups of 16.66$\times$ over LangChain and 17.62$\times$ over RoutIR.
At this load, ReTempo reduces both P95 and P99 latency by more than 58\% in all three arrival patterns, even relative to the best baseline for each metric.

\textbf{Impact of coincident traffic peaks.} At the same mean arrival rate (1.0$\times$ load in Figure~\ref{fig:7}), switching active QA from Poisson arrivals (Steady) to trace arrivals (Mixed) raises LangChain's mean answer latency from 3.24~s to 7.24~s. Aligning search peaks with active QA peaks (Multi-Peak) further raises it to 21.37~s. ReTempo stays below 2~s throughout. Bursts quickly build a retrieval backlog as requests compete for index scans. Under Multi-Peak, retrieval queueing consumes 88.6\% and 81.1\% of answer time in LangChain and RoutIR, respectively. Shared reads and cooperative CPU--DPU scans reduce this to 3.1\% in ReTempo.

\textbf{Scheduling gains with equal retrieval capabilities.} Heterogeneous shared retrieval substantially improves LangChain+ and RoutIR+, yet ReTempo's advantage in tail latency grows with load. At 1.4$\times$ load in Figure~\ref{fig:7}(a), retrieval queueing accounts for less than 3\% of total answer time in all three systems. Yet relative to the next-best system, ReTempo reduces P95 and P99 answer latency by 53.5\% and 49.7\%, respectively, and increases the on-time answer rate by 62.8\%. In both baselines, the slowest 5\% of requests in each trace segment are subscription requests. They spend 79\% of their answer time waiting for the first retrieval to start. By reordering document updates, ReTempo cuts the mean wait before the first retrieval for these requests from 14.40~s to about 2.5~s.

\begin{figure}[tp]
\centering
\includegraphics[width=.98\linewidth]{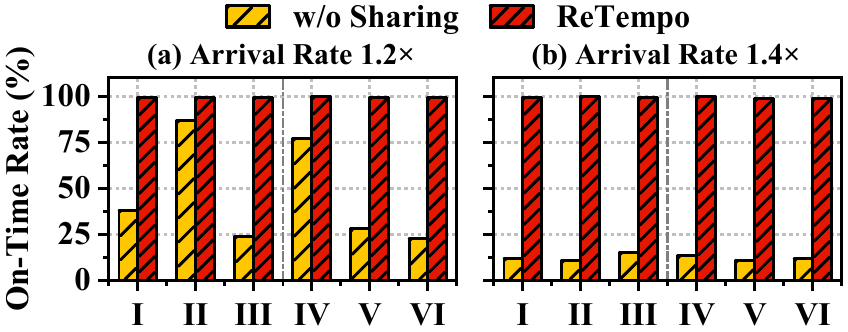}
\caption{On-time delivery of first-round evidence. We include only requests for which both variants start the first retrieval by the answer deadline.}
\Description{First-round evidence availability with and without read sharing.}
\label{fig:9}
\end{figure}

\subsection{Ablation Study}\label{sec:5.3}

We disable cross-request read sharing (w/o Sharing), update scheduling (w/o Update Opt.), or admission optimization (w/o Admission Opt.) one at a time, keeping all other settings fixed. We test six configurations at 1.2$\times$ and 1.4$\times$. Configurations I--III vary the arrival pattern (Mixed, Steady, and Multi-Peak, respectively). Configurations IV--VI use Mixed and vary the active QA workflow mix. All active requests use HyDE in IV. In V, 37.5\% use SubQ, and in VI, 37.5\% use three-round iterative RAG. In the ablation figures, \emph{Mean} denotes the arithmetic mean across the two loads.

ReTempo achieves the highest on-time rate in every configuration (Figure~\ref{fig:8}). Removing cross-request read sharing has the largest impact. The other two optimizations differ in their effects on mean answer latency and the on-time answer rate. In Figure~\ref{fig:8}(b), disabling update scheduling nearly doubles mean answer latency across the six configurations. Disabling admission optimization changes mean latency by less than 1\% but causes a larger drop in the on-time rate.

\begin{figure}[tp]
\centering
\includegraphics[width=\linewidth]{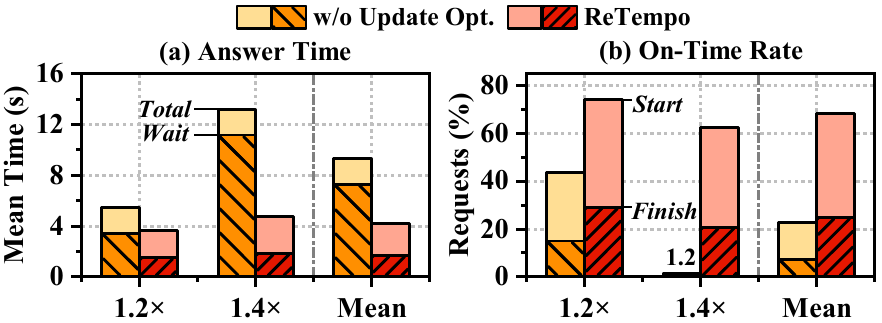}
\caption{Update scheduling for subscription QA. (a) Mean answer latency (Total) includes the wait before retrieval (Wait). (b) Fractions that start retrieval (Start) or finish answering (Finish) by the answer deadline.}
\Description{Wait before retrieval and outcomes for subscription requests under two update policies.}
\label{fig:10}
\end{figure}

\textbf{Impact of cross-request read sharing.} Figure~\ref{fig:9} explains why w/o Sharing performs well in two configurations at 1.2$\times$ load in Figure~\ref{fig:8}. Steady arrivals (II) and less retrieval work (IV) help more requests obtain first-round evidence on time. When peaks coincide (III) or load rises to 1.4$\times$, repeated partition reads intensify memory bandwidth contention, rapidly building up the retrieval queue. Even in II, as load rises from 1.2$\times$ to 1.4$\times$, the increase in retrieval queueing time accounts for 92\% of the increase in mean answer latency for w/o Sharing. ReTempo's on-time rate for first-round evidence stays near 99\% in every configuration.

\begin{figure}[tp]
\centering
\includegraphics[width=\linewidth]{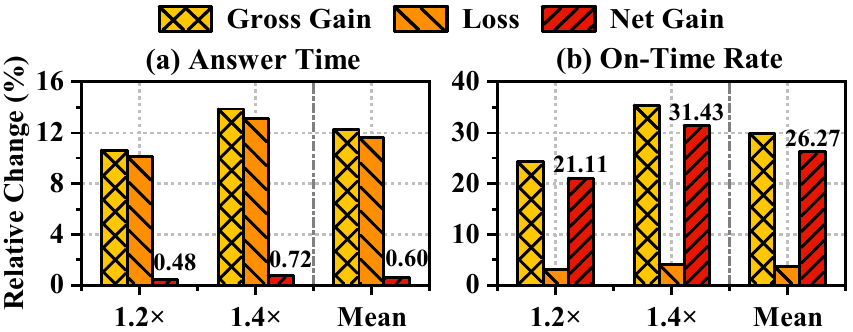}
\caption{Gains relative to default admission measure (a) time saved and (b) the share of answers that change from late to on time. Losses measure the reverse changes. Net gain is the difference between gross gain and loss.}
\Description{Earlier and later completions and changes in deadline outcomes under two admission policies.}
\label{fig:11}
\end{figure}

\textbf{Impact of update scheduling.} Most of the reduction in mean answer latency comes from shortening the wait before subscription requests start retrieval (Figure~\ref{fig:10}(a)). Processing updates in arrival order leaves trigger documents waiting behind documents that arrived earlier. ReTempo prioritizes documents that allow more requests to finish on time. At 1.4$\times$ load, the mean wait before the first retrieval for subscription requests falls from 11.16~s to 1.87~s. This reduction largely explains why the gap in mean answer latency in Figure~\ref{fig:8} widens with load. Earlier publication also leaves more time for retrieval and generation. At 1.4$\times$ in Figure~\ref{fig:10}(b), only 1.2\% of subscriptions in w/o Update Opt. start retrieval on time and none finish on time. With ReTempo, 62.68\% start retrieval on time and 20.71\% receive a complete answer on time.

\textbf{Impact of generation admission optimization.} Even when evidence arrives simultaneously, admission order can affect completion times. Admitting new inputs immediately in arrival order adds prefill work that can slow ongoing decoding and cause deadline misses. ReTempo adjusts admission timing based on how each choice affects completion times, so more requests can finish on time. As Figure~\ref{fig:11}(a) shows, the time saved on some requests roughly offsets the extra time spent on others. Most of the added delay falls on requests that would already miss their deadlines under default admission. Delaying these requests further has no effect on the on-time rate. Among requests whose on-time status changes, far more go from late to on time than in the opposite direction (Figure~\ref{fig:11}(b)). At 1.4$\times$ load, ReTempo raises the on-time rate by 31.43\% with less than a 1\% change in mean answer latency.

\begin{figure}[tp]
\centering
\includegraphics[width=1\linewidth]{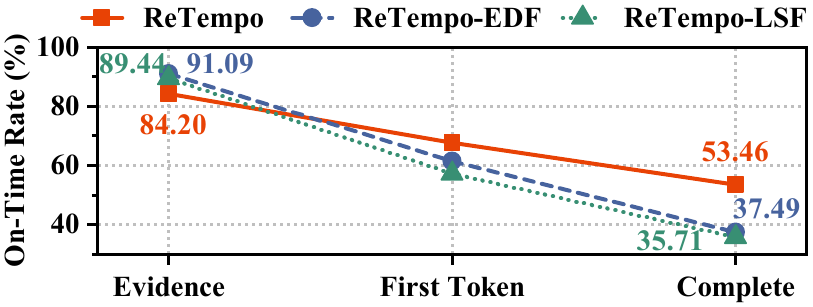}
\caption{On-time rates at 1.4$\times$ load. All three stages use the final answer deadline. Evidence denotes the results of the first retrieval round.}
\Description{The relative ordering of three schedulers changes between obtaining evidence and completing the answer.}
\label{fig:12}
\end{figure}

\setcounter{topnumber}{2}
\textbf{Comparison with EDF and LSF.}
To isolate the differences between ReTempo's algorithms and simpler policies, we retain ReTempo's heterogeneous shared retrieval architecture and schedule updates and generation admission using earliest deadline first (EDF)~\cite{r32} or least slack first (LSF)~\cite{r41}. We call these variants ReTempo-EDF and ReTempo-LSF.
As Figure~\ref{fig:12} shows, both policies deliver first-round retrieval results on time to more requests, but ReTempo overtakes both in the on-time rate by the first token.
EDF prioritizes trigger documents with earlier deadlines without accounting for the remaining generation needs of dependent requests.
For requests that receive first-round results on time only under EDF, 4.4\% of answers finish on time under EDF. For those that receive these results on time only under ReTempo, the corresponding rate is 40.1\%.

LSF also considers remaining execution cost but tends to give higher priority to requests with long answers.
Comparing the admission decisions of LSF and EDF, we find that every long answer that LSF admitted ahead of a deferred short answer missed its deadline.
By accounting for both the remaining work of each request and interference among requests, ReTempo improves the final on-time answer rate by 42.6\% over EDF and 49.7\% over LSF.

\begin{table}[tp]
\centering
\caption{End-to-end gains of ReTempo over LangChain+ across front-end hardware configurations.}\label{tab:4}
\small
\setlength{\tabcolsep}{2pt}
\begin{tabular*}{\columnwidth}{@{\extracolsep{\fill}}cccc@{}}
\toprule
\shortstack{\textbf{Scan}\\\textbf{Cores}} & \textbf{DPU} & \shortstack{\textbf{Answer Time}\\\textbf{Reduction (\%)}} & \shortstack{\textbf{On-Time Rate}\\\textbf{Improvement (\%)}} \\
\midrule
4 & -- & 41.25 & 39.26 \\
6 & -- & 42.24 & 41.20 \\
8 & -- & 42.80 & 41.35 \\
4 & \ding{51} & 42.62 & 41.96 \\
6 & \ding{51} & 43.42 & 42.27 \\
\bottomrule
\end{tabular*}
\end{table}

\begin{figure}[tp]
\centering
\includegraphics[width=.965\linewidth]{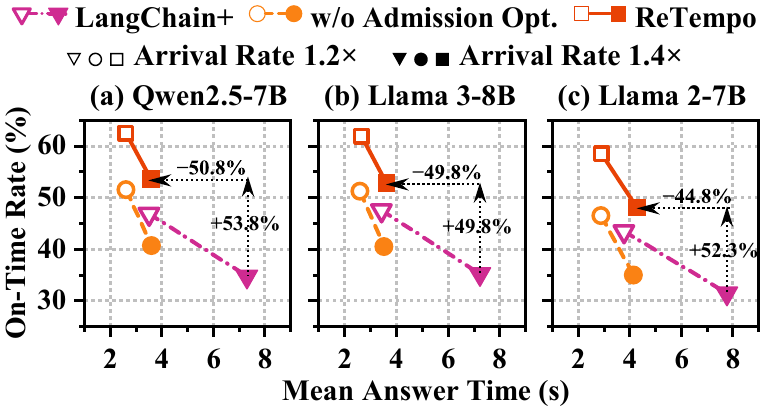}
\caption{Model comparison. Symbols show means across six settings at 1.2$\times$ (open) and 1.4$\times$ (filled). Arrows compare ReTempo with LangChain+ at 1.4$\times$.}
\Description{Mean latency and on-time answer rates for Qwen2.5, Llama 3, and Llama 2 at two loads.}
\label{fig:13}
\end{figure}

\subsection{Sensitivity Analysis}\label{sec:5.4}

\subsubsection{Scheduling Across Models}\label{sec:5.4.1}

A model's tokenizer, chat template, and inference speed all affect request execution cost.
We replace the default generation model with Llama 3-8B-Instruct and Llama 2-7B-Chat in turn, keeping other parameters fixed and collecting measured inference traces for each model for replay.
As Figure~\ref{fig:13} shows, ReTempo achieves an average end-to-end speedup of 1.76$\times$ over LangChain+ across all configurations and raises the on-time answer rate from 39.9\% to 56.1\%.
Its advantage grows with load for all three models.

\begin{figure*}[tp]
\centering
\includegraphics[width=\linewidth]{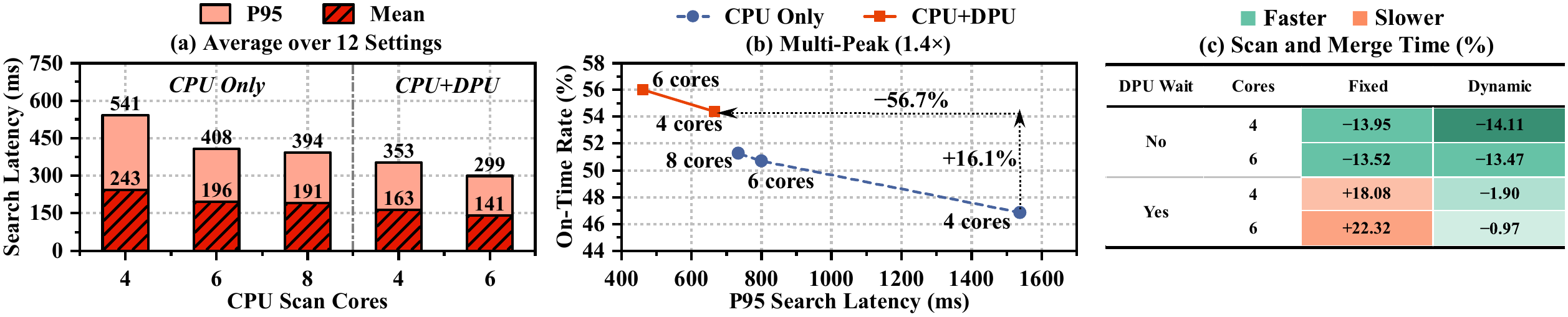}
\caption{Front-end hardware. Panel (c) compares scan and merge times for fixed and dynamic splits against CPU-only retrieval with the same scan core count. DPU Wait denotes predicted waiting for document processing.}
\Description{Search and QA performance with varying CPU core counts and DPU use, including fixed and dynamic assignments.}
\label{fig:14}
\end{figure*}

The choice of generation model also affects contention for inference resources.
In Figure~\ref{fig:13}(b) and (c), for example, Llama 2 processes 16.8\% more input tokens than Llama 3 given identical retrieval results.
At 1.4$\times$ load, ReTempo's mean answer latency is 0.65~s higher with Llama 2 than with Llama 3, with 81.4\% of the increase attributable to additional inference queueing.
Even so, for all three models, ReTempo at the higher load of 1.4$\times$ achieves a higher on-time answer rate than the baselines at 1.2$\times$.

\subsubsection{Impact of Front-End Hardware}\label{sec:5.4.2}

To study the impact of front-end hardware, we run index scans on four, six, or eight CPU cores and also test the four- and six-core configurations with a DPU.

\textbf{Benefits of heterogeneous retrieval.}
As Figure~\ref{fig:14}(a) shows, increasing the number of CPU scan cores from six to eight reduces mean search latency by only 2.5\%, whereas adding a DPU to six scan cores reduces it by 27.7\%.
This agrees with our observation in \S\ref{sec:3.1} that adding CPU cores yields little benefit once scans saturate host memory bandwidth.
With the DPU's independent memory bandwidth, ReTempo with just four CPU scan cores achieves lower mean and P95 search latency than the eight-core CPU-only configuration in every setting.

When search and QA traffic peak together, the additional retrieval capacity further reduces the backlog.
As Figure~\ref{fig:14}(b) shows, under Multi-Peak at 1.4$\times$ load, adding a DPU while holding the number of CPU scan cores at four cuts the mean queueing time of search requests by 62.4\%.
This reduces P95 search latency by 56.7\% and increases the on-time answer rate by 16.1\% in relative terms.

\textbf{Benefits of dynamic work assignment.}
As document preprocessing and index scans compete for DPU compute resources, a fixed work split cannot readily adapt to changes in device load.
As Figure~\ref{fig:14}(c) shows, when the DPU can start scanning immediately, both fixed and dynamic assignments reduce scan and merge time by about 14\%.
When scans must wait for the DPU to finish processing documents, however, a fixed split increases execution time by more than 18\% over CPU-only retrieval.
ReTempo reduces or eliminates the scan work assigned to the DPU for about 78\% of these requests, avoiding the performance loss from waiting for the device.

\textbf{Scheduling gains across hardware configurations.}
We further compare ReTempo and LangChain+ on identical hardware.
Table~\ref{tab:4} shows consistent gains for ReTempo across all five hardware configurations.
Even with CPU-only retrieval, ReTempo reduces mean answer latency by more than 41\% and increases the on-time answer rate by more than 39\% in relative terms, showing that its scheduling gains extend beyond the heterogeneous CPU--DPU retrieval architecture.

\subsection{Scheduling Overhead and Decision Quality}\label{sec:5.5}

\textbf{Online scheduling overhead.}
Across the 12 configurations in \S\ref{sec:5.3}, ReTempo's scheduling decisions take 411~$\mu$s on average for knowledge updates, 93~$\mu$s for retrieval, and 238~$\mu$s for generation.
Together, these decisions account for 0.58\% of system runtime on average and at most 0.85\%.

\begin{figure}[tp]
\centering
\includegraphics[width=\linewidth]{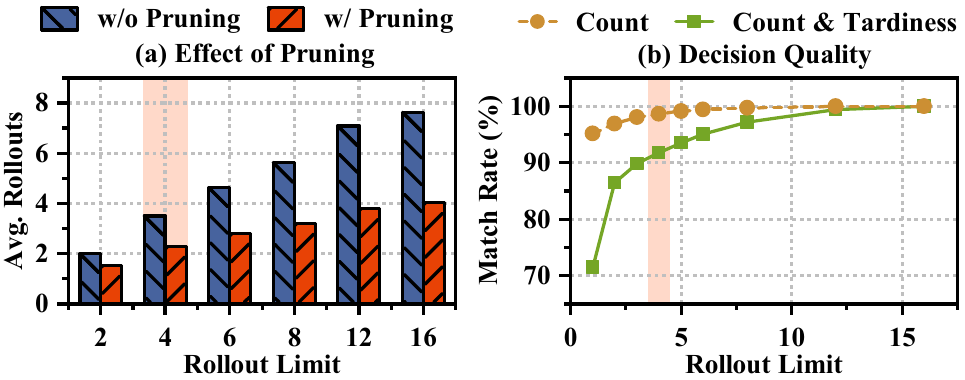}
\caption{Search cost and decision quality. (a) Mean number of full simulations per decision. (b) Fraction of decisions matching exhaustive search on the predicted number of on-time completions (Count) or on both count and tardiness (Count \& Tardiness). Shading marks the default.}
\Description{Full simulations and agreement with exhaustive search under different simulation limits.}
\label{fig:15}
\end{figure}

\textbf{Search overhead and decision quality.}
We conduct an offline replay of the generation admission decisions recorded during the experiments and compare the results with those of exhaustive search.
As Figure~\ref{fig:15}(a) shows, upper-bound pruning alone reduces the number of full simulations by up to 47\% while preserving the optimal score.
To further reduce search overhead, we cap the number of full simulations per decision.
As Figure~\ref{fig:15}(b) shows, even with at most four plans fully simulated per decision, 98.6\% of decisions attain the optimal predicted number of on-time completions.
Additional simulations yield little improvement in this primary objective, so ReTempo sets the default limit to four.

\section{Related Work}\label{sec:6}

\textbf{RAG serving optimizations.}
Prior work improves RAG serving through resource allocation~\cite{r17}, retrieval scale, and generation strategies~\cite{r46}.
To reduce waiting between retrieval and generation, TeleRAG~\cite{r31} uses idle time during generation to prefetch index partitions for subsequent retrieval, while HedraRAG~\cite{r13} improves resource utilization across stages through fine-grained pipelining.
Harmonia~\cite{r1} further adjusts request priorities and resource allocations based on system load and request progress to reduce SLO violations.

In an evolving knowledge base, requests can also share the work of updating documents and reading the index.
ReTempo focuses on exploiting these opportunities to deliver complete answers to more requests by their individual deadlines.

\textbf{Cross-request sharing and heterogeneous retrieval.}
RAGCache~\cite{r20} and CacheBlend~\cite{r57} reduce redundant computation by reusing KV caches for identical passages retrieved by different requests.
Retrieval itself also offers opportunities for sharing across requests. RoutIR~\cite{r55} improves concurrent retrieval through asynchronous batching, and Faiss~\cite{r39} and CABANA~\cite{r25} further group queries that access the same index partitions.
Prior work also accelerates vector retrieval using dedicated accelerators~\cite{r18}, storage devices~\cite{r7,r36}, and DPUs~\cite{r24}.
ReTempo assigns scan work to the CPU and DPU by index partition to preserve shared reads across requests while exploiting the independent memory bandwidth of the two devices. It dynamically adjusts the split based on the document processing load.

\textbf{Updates to evolving knowledge bases.}
SPFresh~\cite{r54} reduces vector index update costs through local rebalancing, while Quake~\cite{r40} dynamically adjusts index partitions based on data updates and query access patterns.
StreamRAG~\cite{r16} schedules retrieval requests based on lock states during index updates and on query traffic to reduce contention between concurrent reads and writes.
In subscription QA, the publication time of a new document also determines when multiple dependent requests can begin retrieval.
ReTempo considers the update cost of each document and the deadlines and remaining work of its dependent requests, optimizing the publication order for the predicted number of on-time answers.

\textbf{SLO-aware inference scheduling.}
Sarathi-Serve~\cite{r3} and DistServe~\cite{r60} reduce interference between prefill and decoding through chunked prefill and disaggregated deployment of the two phases, respectively.
JITServe~\cite{r59} improves inference goodput by revising estimates of the work remaining for each request as generation progresses.
In RAG serving, admitting new inputs may both slow requests that are decoding and increase the wait for requests about to receive retrieval results.
ReTempo incorporates predicted retrieval result arrival times into generation admission decisions and chooses when to admit inputs based on how each plan affects request completion times.

\section{Conclusion}\label{sec:7}

We presented ReTempo, a deadline-aware RAG serving system for evolving knowledge bases.
By organizing cooperative CPU--DPU retrieval by index partition, ReTempo preserves opportunities to share reads across requests while exploiting the DPU's independent memory bandwidth to overcome the host's retrieval bandwidth bottleneck.
We further showed that delivering retrieval results on time to more requests does not necessarily yield more complete answers on time.
ReTempo therefore coordinates knowledge updates and model inference based on how document publication order and admission timing affect each request's completion time, translating the efficiency of shared execution into lower end-to-end latency and a higher on-time answer rate.


\begin{thebibliography}{60}

\bibitem{r1}
Saurabh Agarwal, Bodun Hu, Luis Pabon, Myungjin Lee, Jayanth Srinivasa, and Aditya Akella. 2026. \href{https://arxiv.org/abs/2505.07833v2}{Harmonia: End-to-End RAG Serving Optimization.} arXiv:2505.07833v2. \url{https://arxiv.org/abs/2505.07833v2}

\bibitem{r2}
Amey Agrawal, Nitin Kedia, Jayashree Mohan, Ashish Panwar, Nipun Kwatra, Bhargav S. Gulavani, Ramachandran Ramjee, and Alexey Tumanov. 2024. \href{https://proceedings.mlsys.org/paper_files/paper/2024/hash/b74a8de47d2b3c928360e0a011f48351-Abstract-Conference.html}{Vidur: A Large-Scale Simulation Framework for LLM Inference.} In \emph{Proceedings of Machine Learning and Systems}, Vol. 6, 351--366. \url{https://proceedings.mlsys.org/paper_files/paper/2024/hash/b74a8de47d2b3c928360e0a011f48351-Abstract-Conference.html}

\bibitem{r3}
Amey Agrawal, Nitin Kedia, Ashish Panwar, Jayashree Mohan, Nipun Kwatra, Bhargav Gulavani, Alexey Tumanov, and Ramachandran Ramjee. 2024. \href{https://www.usenix.org/conference/osdi24/presentation/agrawal}{Taming Throughput-Latency Tradeoff in LLM Inference with Sarathi-Serve.} In \emph{18th USENIX Symposium on Operating Systems Design and Implementation (OSDI 24)}. USENIX Association, 117--134. \url{https://www.usenix.org/conference/osdi24/presentation/agrawal}

\bibitem{r4}
Akari Asai, Zeqiu Wu, Yizhong Wang, Avirup Sil, and Hannaneh Hajishirzi. 2024. \href{https://openreview.net/forum?id=hSyW5go0v8}{Self-RAG: Learning to Retrieve, Generate, and Critique through Self-Reflection.} In \emph{The Twelfth International Conference on Learning Representations (ICLR 2024)}. \url{https://openreview.net/forum?id=hSyW5go0v8}

\bibitem{r5}
Dimitri P. Bertsekas, John N. Tsitsiklis, and Cynara Wu. 1997. \href{https://doi.org/10.1023/A:1009635226865}{Rollout Algorithms for Combinatorial Optimization.} \emph{J. Heuristics} 3, 3 (1997), 245--262. \href{https://doi.org/10.1023/A:1009635226865}{\nolinkurl{doi:10.1023/A:1009635226865}}

\bibitem{r6}
Harrison Chase. 2022. \href{https://github.com/langchain-ai/langchain}{LangChain.} GitHub repository. Retrieved December 30, 2026 from \url{https://github.com/langchain-ai/langchain}

\bibitem{r7}
Kangqi Chen, Rakesh Nadig, Manos Frouzakis, Nika Mansouri Ghiasi, Yu Liang, Haiyu Mao, Jisung Park, Mohammad Sadrosadati, and Onur Mutlu. 2025. \href{https://doi.org/10.1145/3695053.3731116}{REIS: A High-Performance and Energy-Efficient Retrieval System with In-Storage Processing.} In \emph{Proceedings of the 52nd Annual International Symposium on Computer Architecture (ISCA '25)}. Association for Computing Machinery, New York, NY, USA, 1171--1192. \href{https://doi.org/10.1145/3695053.3731116}{\nolinkurl{doi:10.1145/3695053.3731116}}

\bibitem{r8}
Common Crawl. 2016. \href{https://commoncrawl.org/blog/news-dataset-available}{News Dataset Available.} CC-NEWS archive. Retrieved December 14, 2026 from \url{https://commoncrawl.org/blog/news-dataset-available}

\bibitem{r9}
Luyu Gao, Xueguang Ma, Jimmy Lin, and Jamie Callan. 2023. \href{https://doi.org/10.18653/v1/2023.acl-long.99}{Precise Zero-Shot Dense Retrieval without Relevance Labels.} In \emph{Proceedings of the 61st Annual Meeting of the Association for Computational Linguistics (Volume 1: Long Papers)}. Association for Computational Linguistics, Toronto, Canada, 1762--1777. \href{https://doi.org/10.18653/v1/2023.acl-long.99}{\nolinkurl{doi:10.18653/v1/2023.acl-long.99}}

\bibitem{r10}
Dimitrios Giouroukis, Dwi P. A. Nugroho, Varun Pandey, Steffen Zeuch, and Volker Markl. 2025. \href{https://doi.org/10.14778/3773731.3773743}{Analyzing Near-Network Hardware Acceleration with Co-Processing on DPUs.} \emph{Proc. VLDB Endow.} 18, 13 (2025), 5689--5702. \href{https://doi.org/10.14778/3773731.3773743}{\nolinkurl{doi:10.14778/3773731.3773743}}

\bibitem{r11}
Kishen N Gowda, Laxman Dhulipala, Lars Gottesbüren, and Rajesh Jayaram. 2026. \href{https://arxiv.org/abs/2611.09040}{MV-IVF: Multi-Vector Retrieval via Multi-Vector Clustering.} arXiv:2611.09040. \url{https://arxiv.org/abs/2611.09040}

\bibitem{r12}
Xanh Ho, Anh-Khoa Duong Nguyen, Saku Sugawara, and Akiko Aizawa. 2020. \href{https://doi.org/10.18653/v1/2020.coling-main.580}{Constructing A Multi-hop QA Dataset for Comprehensive Evaluation of Reasoning Steps.} In \emph{Proceedings of the 28th International Conference on Computational Linguistics}. International Committee on Computational Linguistics, Barcelona, Spain (Online), 6609--6625. \href{https://doi.org/10.18653/v1/2020.coling-main.580}{\nolinkurl{doi:10.18653/v1/2020.coling-main.580}}

\bibitem{r13}
Zhengding Hu, Vibha Murthy, Zaifeng Pan, Wanlu Li, Xiaoyi Fang, Yufei Ding, and Yuke Wang. 2025. \href{https://doi.org/10.1145/3731569.3764806}{HedraRAG: Co-Optimizing Generation and Retrieval for Heterogeneous RAG Workflows.} In \emph{Proceedings of the ACM SIGOPS 31st Symposium on Operating Systems Principles (SOSP '25)}. Association for Computing Machinery, New York, NY, USA, 623--638. \href{https://doi.org/10.1145/3731569.3764806}{\nolinkurl{doi:10.1145/3731569.3764806}}

\bibitem{r14}
Gautier Izacard and Edouard Grave. 2021. \href{https://doi.org/10.18653/v1/2021.eacl-main.74}{Leveraging Passage Retrieval with Generative Models for Open Domain Question Answering.} In \emph{Proceedings of the 16th Conference of the European Chapter of the Association for Computational Linguistics: Main Volume}. Association for Computational Linguistics, Online, 874--880. \href{https://doi.org/10.18653/v1/2021.eacl-main.74}{\nolinkurl{doi:10.18653/v1/2021.eacl-main.74}}

\bibitem{r15}
Hervé Jégou, Matthijs Douze, and Cordelia Schmid. 2011. \href{https://doi.org/10.1109/TPAMI.2010.57}{Product Quantization for Nearest Neighbor Search.} \emph{IEEE Trans. Pattern Anal. Mach. Intell.} 33, 1 (2011), 117--128. \href{https://doi.org/10.1109/TPAMI.2010.57}{\nolinkurl{doi:10.1109/TPAMI.2010.57}}

\bibitem{r16}
Yeonwoo Jeong, Kyuli Park, and Sungyong Park. 2025. \href{https://doi.org/10.1109/CCGRID64434.2025.00065}{StreamRAG: A Lock-Aware and Traffic-Aware Query Coordinator in Stream-Based RAG Systems.} In \emph{2025 IEEE 25th International Symposium on Cluster, Cloud and Internet Computing (CCGrid)}. IEEE, Piscataway, NJ, USA, 1--10. \href{https://doi.org/10.1109/CCGRID64434.2025.00065}{\nolinkurl{doi:10.1109/CCGRID64434.2025.00065}}

\bibitem{r17}
Wenqi Jiang, Suvinay Subramanian, Cat Graves, Gustavo Alonso, Amir Yazdanbakhsh, and Vidushi Dadu. 2025. \href{https://doi.org/10.1145/3695053.3731093}{RAGO: Systematic Performance Optimization for Retrieval-Augmented Generation Serving.} In \emph{Proceedings of the 52nd Annual International Symposium on Computer Architecture (ISCA '25)}. Association for Computing Machinery, New York, NY, USA, 974--989. \href{https://doi.org/10.1145/3695053.3731093}{\nolinkurl{doi:10.1145/3695053.3731093}}

\bibitem{r18}
Wenqi Jiang, Marco Zeller, Roger Waleffe, Torsten Hoefler, and Gustavo Alonso. 2024. \href{https://doi.org/10.14778/3696435.3696439}{Chameleon: A Heterogeneous and Disaggregated Accelerator System for Retrieval-Augmented Language Models.} \emph{Proc. VLDB Endow.} 18, 1 (2024), 42--52. \href{https://doi.org/10.14778/3696435.3696439}{\nolinkurl{doi:10.14778/3696435.3696439}}

\bibitem{r19}
Zhengbao Jiang, Frank Xu, Luyu Gao, Zhiqing Sun, Qian Liu, Jane Dwivedi-Yu, Yiming Yang, Jamie Callan, and Graham Neubig. 2023. \href{https://doi.org/10.18653/v1/2023.emnlp-main.495}{Active Retrieval Augmented Generation.} In \emph{Proceedings of the 2023 Conference on Empirical Methods in Natural Language Processing}. Association for Computational Linguistics, Singapore, 7969--7992. \href{https://doi.org/10.18653/v1/2023.emnlp-main.495}{\nolinkurl{doi:10.18653/v1/2023.emnlp-main.495}}

\bibitem{r20}
Chao Jin, Zili Zhang, Xuanlin Jiang, Fangyue Liu, Shufan Liu, Xuanzhe Liu, and Xin Jin. 2025. \href{https://doi.org/10.1145/3768628}{RAGCache: Efficient Knowledge Caching for Retrieval-Augmented Generation.} \emph{ACM Trans. Comput. Syst.} 44, 1, Article 2 (November 2025), 27 pages. \href{https://doi.org/10.1145/3768628}{\nolinkurl{doi:10.1145/3768628}}

\bibitem{r21}
Jeff Johnson, Matthijs Douze, and Hervé Jégou. 2021. \href{https://doi.org/10.1109/TBDATA.2019.2921572}{Billion-Scale Similarity Search with GPUs.} \emph{IEEE Trans. Big Data} 7, 3 (2021), 535--547. \href{https://doi.org/10.1109/TBDATA.2019.2921572}{\nolinkurl{doi:10.1109/TBDATA.2019.2921572}}

\bibitem{r22}
Mandar Joshi, Eunsol Choi, Daniel Weld, and Luke Zettlemoyer. 2017. \href{https://doi.org/10.18653/v1/P17-1147}{TriviaQA: A Large Scale Distantly Supervised Challenge Dataset for Reading Comprehension.} In \emph{Proceedings of the 55th Annual Meeting of the Association for Computational Linguistics (Volume 1: Long Papers)}. Association for Computational Linguistics, Vancouver, Canada, 1601--1611. \href{https://doi.org/10.18653/v1/P17-1147}{\nolinkurl{doi:10.18653/v1/P17-1147}}

\bibitem{r23}
Vladimir Karpukhin, Barlas Oguz, Sewon Min, Patrick Lewis, Ledell Wu, Sergey Edunov, Danqi Chen, and Wen-tau Yih. 2020. \href{https://doi.org/10.18653/v1/2020.emnlp-main.550}{Dense Passage Retrieval for Open-Domain Question Answering.} In \emph{Proceedings of the 2020 Conference on Empirical Methods in Natural Language Processing (EMNLP)}. Association for Computational Linguistics, Online, 6769--6781. \href{https://doi.org/10.18653/v1/2020.emnlp-main.550}{\nolinkurl{doi:10.18653/v1/2020.emnlp-main.550}}

\bibitem{r24}
Kihwan Kim, Hyungsun Yoo, Woojung Kim, Donghyun Min, Myungcheol Lee, Jihoon Yang, Weikuan Yu, and Youngjae Kim. 2026. \href{https://doi.org/10.1109/CCGrid68966.2026.00033}{VEX: Scaling HNSW-Based Vector Search with DPU Memory and Parallelism.} In \emph{2026 IEEE 26th International Symposium on Cluster, Cloud and Internet Computing (CCGrid)}. IEEE, Piscataway, NJ, USA, 243--253. \href{https://doi.org/10.1109/CCGrid68966.2026.00033}{\nolinkurl{doi:10.1109/CCGrid68966.2026.00033}}

\bibitem{r25}
Minho Kim, Houxiang Ji, Jaeyoung Kang, Hwanjun Lee, Daehoon Kim, and Nam Sung Kim. 2025. \href{https://doi.org/10.1109/LCA.2025.3596970}{CABANA: Cluster-Aware Query Batching for Accelerating Billion-Scale ANNS With Intel AMX.} \emph{IEEE Comput. Archit. Lett.} 24, 2 (2025), 289--292. \href{https://doi.org/10.1109/LCA.2025.3596970}{\nolinkurl{doi:10.1109/LCA.2025.3596970}}

\bibitem{r26}
Tom Kwiatkowski, Jennimaria Palomaki, Olivia Redfield, Michael Collins, Ankur Parikh, Chris Alberti, Danielle Epstein, Illia Polosukhin, Jacob Devlin, Kenton Lee, Kristina Toutanova, Llion Jones, Matthew Kelcey, Ming-Wei Chang, Andrew M. Dai, Jakob Uszkoreit, Quoc Le, and Slav Petrov. 2019. \href{https://doi.org/10.1162/tacl_a_00276}{Natural Questions: A Benchmark for Question Answering Research.} \emph{Trans. Assoc. Comput. Linguist.} 7 (2019), 453--466. \href{https://doi.org/10.1162/tacl_a_00276}{\nolinkurl{doi:10.1162/tacl_a_00276}}

\bibitem{r27}
Woosuk Kwon, Zhuohan Li, Siyuan Zhuang, Ying Sheng, Lianmin Zheng, Cody Hao Yu, Joseph Gonzalez, Hao Zhang, and Ion Stoica. 2023. \href{https://doi.org/10.1145/3600006.3613165}{Efficient Memory Management for Large Language Model Serving with PagedAttention.} In \emph{Proceedings of the 29th Symposium on Operating Systems Principles (SOSP '23)}. Association for Computing Machinery, New York, NY, USA, 611--626. \href{https://doi.org/10.1145/3600006.3613165}{\nolinkurl{doi:10.1145/3600006.3613165}}

\bibitem{r28}
LangChain. 2026. \href{https://reference.langchain.com/python/langchain-core/runnables/base/RunnableParallel}{RunnableParallel.} LangChain Core Python API. Retrieved December 14, 2026 from \url{https://reference.langchain.com/python/langchain-core/runnables/base/RunnableParallel}

\bibitem{r29}
lauyeeyu. 2026. \href{https://huggingface.co/datasets/lauyeeyu/TeleRAG-Dataset}{TeleRAG-Dataset.} Hugging Face Datasets. Retrieved December 14, 2026 from \url{https://huggingface.co/datasets/lauyeeyu/TeleRAG-Dataset}

\bibitem{r30}
Patrick Lewis, Ethan Perez, Aleksandra Piktus, Fabio Petroni, Vladimir Karpukhin, Naman Goyal, Heinrich Küttler, Mike Lewis, Wen-tau Yih, Tim Rocktäschel, Sebastian Riedel, and Douwe Kiela. 2020. \href{https://proceedings.neurips.cc/paper/2020/hash/6b493230205f780e1bc26945df7481e5-Abstract.html}{Retrieval-Augmented Generation for Knowledge-Intensive NLP Tasks.} In \emph{Advances in Neural Information Processing Systems}, Vol. 33. Curran Associates, Inc., Red Hook, NY, USA, 9459--9474. \url{https://proceedings.neurips.cc/paper/2020/hash/6b493230205f780e1bc26945df7481e5-Abstract.html}

\bibitem{r31}
Chien-Yu Lin, Keisuke Kamahori, Yiyu Liu, Xiaoxiang Shi, Madhav Kashyap, Yile Gu, Rulin Shao, Zihao Ye, Kan Zhu, Rohan Kadekodi, Stephanie Wang, Arvind Krishnamurthy, Luis Ceze, and Baris Kasikci. 2026. \href{https://mlsys.org/2026/papers/16e2a5ed-6778-5a5e-a298-344549ed6d3b}{TeleRAG: Efficient Retrieval-Augmented Generation Inference with Lookahead Retrieval.} In \emph{Proceedings of Machine Learning and Systems}, Vol. 8, 673--688. \url{https://mlsys.org/2026/papers/16e2a5ed-6778-5a5e-a298-344549ed6d3b}

\bibitem{r32}
C. L. Liu and James W. Layland. 1973. \href{https://doi.org/10.1145/321738.321743}{Scheduling Algorithms for Multiprogramming in a Hard-Real-Time Environment.} \emph{J. ACM} 20, 1 (1973), 46--61. \href{https://doi.org/10.1145/321738.321743}{\nolinkurl{doi:10.1145/321738.321743}}

\bibitem{r33}
Ming Liu, Tianyi Cui, Henry Schuh, Arvind Krishnamurthy, Simon Peter, and Karan Gupta. 2019. \href{https://doi.org/10.1145/3341302.3342079}{Offloading Distributed Applications onto SmartNICs using iPipe.} In \emph{Proceedings of the ACM Special Interest Group on Data Communication (SIGCOMM '19)}. Association for Computing Machinery, New York, NY, USA, 318--333. \href{https://doi.org/10.1145/3341302.3342079}{\nolinkurl{doi:10.1145/3341302.3342079}}

\bibitem{r34}
Zhongdong Liu, Liang Huang, Bin Li, and Bo Ji. 2020. \href{https://doi.org/10.1109/INFOCOMWKSHPS50562.2020.9162767}{Anti-Aging Scheduling in Single-Server Queues: A Systematic and Comparative Study.} In \emph{IEEE INFOCOM 2020 - IEEE Conference on Computer Communications Workshops (INFOCOM WKSHPS)}. IEEE, Piscataway, NJ, USA, 309--316. \href{https://doi.org/10.1109/INFOCOMWKSHPS50562.2020.9162767}{\nolinkurl{doi:10.1109/INFOCOMWKSHPS50562.2020.9162767}}

\bibitem{r35}
LlamaIndex. [n. d.]. \href{https://docs.llamaindex.ai/en/stable/examples/query_engine/sub_question_query_engine/}{Sub Question Query Engine.} LlamaIndex Documentation. Retrieved December 14, 2026 from \url{https://docs.llamaindex.ai/en/stable/examples/query_engine/sub_question_query_engine/}

\bibitem{r36}
Rohan Mahapatra, Harsha Santhanam, Christopher Priebe, Hanyang Xu, and Hadi Esmaeilzadeh. 2025. \href{https://doi.org/10.1145/3695053.3731032}{In-Storage Acceleration of Retrieval Augmented Generation as a Service.} In \emph{Proceedings of the 52nd Annual International Symposium on Computer Architecture (ISCA '25)}. Association for Computing Machinery, New York, NY, USA, 450--466. \href{https://doi.org/10.1145/3695053.3731032}{\nolinkurl{doi:10.1145/3695053.3731032}}

\bibitem{r37}
Meilisearch. 2026. \href{https://www.meilisearch.com/docs/capabilities/indexing/tasks_and_batches/async_operations}{Tasks and asynchronous operations.} Meilisearch Documentation. Retrieved December 30, 2026 from \url{https://www.meilisearch.com/docs/capabilities/indexing/tasks_and_batches/async_operations}

\bibitem{r38}
Meta AI. 2024. \href{https://huggingface.co/meta-llama/Meta-Llama-3-8B-Instruct}{Meta-Llama-3-8B-Instruct.} Model card. Retrieved December 14, 2026 from \url{https://huggingface.co/meta-llama/Meta-Llama-3-8B-Instruct}

\bibitem{r39}
Meta Platforms. [n. d.]. \href{https://github.com/facebookresearch/faiss/blob/main/contrib/big_batch_search.py}{Faiss: Big Batch Search.} Faiss source code, contrib/big\_batch\_search.py. Retrieved December 14, 2026 from \url{https://github.com/facebookresearch/faiss/blob/main/contrib/big_batch_search.py}

\bibitem{r40}
Jason Mohoney, Devesh Sarda, Mengze Tang, Shihabur Rahman Chowdhury, Anil Pacaci, Ihab F. Ilyas, Theodoros Rekatsinas, and Shivaram Venkataraman. 2025. \href{https://www.usenix.org/conference/osdi25/presentation/mohoney}{Quake: Adaptive Indexing for Vector Search.} In \emph{19th USENIX Symposium on Operating Systems Design and Implementation (OSDI 25)}. USENIX Association, 153--169. \url{https://www.usenix.org/conference/osdi25/presentation/mohoney}

\bibitem{r41}
Aloysius Ka-Lau Mok. 1983. \href{https://hdl.handle.net/1721.1/149573}{Fundamental Design Problems of Distributed Systems for the Hard-Real-Time Environment.} Technical Report MIT/LCS/TR-297. Massachusetts Institute of Technology, Laboratory for Computer Science, Cambridge, MA, USA. \url{https://hdl.handle.net/1721.1/149573}

\bibitem{r42}
J. Michael Moore. 1968. \href{https://doi.org/10.1287/mnsc.15.1.102}{An n Job, One Machine Sequencing Algorithm for Minimizing the Number of Late Jobs.} \emph{Management Science} 15, 1 (1968), 102--109. \href{https://doi.org/10.1287/mnsc.15.1.102}{\nolinkurl{doi:10.1287/mnsc.15.1.102}}

\bibitem{r43}
NVIDIA. 2026. \href{https://docs.nvidia.com/reference-architectures/enterprise-rag-ingestion-scaling-guide/rag-ingestion-pipeline-workflow}{RAG Ingestion Pipeline Workflow.} NVIDIA Reference Architectures. Retrieved December 30, 2026 from \url{https://docs.nvidia.com/reference-architectures/enterprise-rag-ingestion-scaling-guide/rag-ingestion-pipeline-workflow}

\bibitem{r44}
Yuchen Peng, Dingyu Yang, Zhongle Xie, Ji Sun, Lidan Shou, Ke Chen, and Gang Chen. 2026. \href{https://doi.org/10.14778/3796195.3796216}{SVFusion: A CPU-GPU Co-Processing Architecture for Large-Scale Real-Time Vector Search.} \emph{Proc. VLDB Endow.} 19, 5 (2026), 1074--1087. \href{https://doi.org/10.14778/3796195.3796216}{\nolinkurl{doi:10.14778/3796195.3796216}}

\bibitem{r45}
Qwen Team. 2024. \href{https://huggingface.co/Qwen/Qwen2.5-7B-Instruct}{Qwen2.5-7B-Instruct.} Model card. Retrieved December 14, 2026 from \url{https://huggingface.co/Qwen/Qwen2.5-7B-Instruct}

\bibitem{r46}
Siddhant Ray, Rui Pan, Zhuohan Gu, Kuntai Du, Shaoting Feng, Ganesh Ananthanarayanan, Ravi Netravali, and Junchen Jiang. 2025. \href{https://doi.org/10.1145/3731569.3764855}{METIS: Fast Quality-Aware RAG Systems with Configuration Adaptation.} In \emph{Proceedings of the ACM SIGOPS 31st Symposium on Operating Systems Principles (SOSP '25)}. Association for Computing Machinery, New York, NY, USA, 606--622. \href{https://doi.org/10.1145/3731569.3764855}{\nolinkurl{doi:10.1145/3731569.3764855}}

\bibitem{r47}
Zhihong Shao, Yeyun Gong, Yelong Shen, Minlie Huang, Nan Duan, and Weizhu Chen. 2023. \href{https://doi.org/10.18653/v1/2023.findings-emnlp.620}{Enhancing Retrieval-Augmented Large Language Models with Iterative Retrieval-Generation Synergy.} In \emph{Findings of the Association for Computational Linguistics: EMNLP 2023}. Association for Computational Linguistics, Singapore, 9248--9274. \href{https://doi.org/10.18653/v1/2023.findings-emnlp.620}{\nolinkurl{doi:10.18653/v1/2023.findings-emnlp.620}}

\bibitem{r48}
Yixuan Tang and Yi Yang. 2024. \href{https://openreview.net/forum?id=t4eB3zYWBK}{MultiHop-RAG: Benchmarking Retrieval-Augmented Generation for Multi-Hop Queries.} In \emph{First Conference on Language Modeling (COLM 2024)}. \url{https://openreview.net/forum?id=t4eB3zYWBK}

\bibitem{r49}
Hugo Touvron, Louis Martin, Kevin Stone, Peter Albert, Amjad Almahairi, Yasmine Babaei, Nikolay Bashlykov, Soumya Batra, Prajjwal Bhargava, Shruti Bhosale, Dan Bikel, Lukas Blecher, Cristian Canton Ferrer, Moya Chen, Guillem Cucurull, David Esiobu, Jude Fernandes, Jeremy Fu, Wenyin Fu, Brian Fuller, Cynthia Gao, Vedanuj Goswami, Naman Goyal, Anthony Hartshorn, Saghar Hosseini, Rui Hou, Hakan Inan, Marcin Kardas, Viktor Kerkez, Madian Khabsa, Isabel Kloumann, Artem Korenev, Punit Singh Koura, Marie-Anne Lachaux, Thibaut Lavril, Jenya Lee, Diana Liskovich, Yinghai Lu, Yuning Mao, Xavier Martinet, Todor Mihaylov, Pushkar Mishra, Igor Molybog, Yixin Nie, Andrew Poulton, Jeremy Reizenstein, Rashi Rungta, Kalyan Saladi, Alan Schelten, Ruan Silva, Eric Michael Smith, Ranjan Subramanian, Xiaoqing Ellen Tan, Binh Tang, Ross Taylor, Adina Williams, Jian Xiang Kuan, Puxin Xu, Zheng Yan, Iliyan Zarov, Yuchen Zhang, Angela Fan, Melanie Kambadur, Sharan Narang, Aurelien Rodriguez, Robert Stojnic, Sergey Edunov, and Thomas Scialom. 2023. \href{https://arxiv.org/abs/2307.09288}{Llama 2: Open Foundation and Fine-Tuned Chat Models.} arXiv:2307.09288. \url{https://arxiv.org/abs/2307.09288}

\bibitem{r50}
Harsh Trivedi, Niranjan Balasubramanian, Tushar Khot, and Ashish Sabharwal. 2023. \href{https://doi.org/10.18653/v1/2023.acl-long.557}{Interleaving Retrieval with Chain-of-Thought Reasoning for Knowledge-Intensive Multi-Step Questions.} In \emph{Proceedings of the 61st Annual Meeting of the Association for Computational Linguistics (Volume 1: Long Papers)}. Association for Computational Linguistics, Toronto, Canada, 10014--10037. \href{https://doi.org/10.18653/v1/2023.acl-long.557}{\nolinkurl{doi:10.18653/v1/2023.acl-long.557}}

\bibitem{r51}
vLLM Project. 2026. \href{https://docs.vllm.ai/en/v0.16.0/api/vllm/config/scheduler/}{SchedulerConfig.} vLLM v0.16.0 API Reference. Retrieved December 14, 2026 from \url{https://docs.vllm.ai/en/v0.16.0/api/vllm/config/scheduler/}

\bibitem{r52}
Liang Wang, Nan Yang, Xiaolong Huang, Binxing Jiao, Linjun Yang, Daxin Jiang, Rangan Majumder, and Furu Wei. 2022. \href{https://arxiv.org/abs/2212.03533}{Text Embeddings by Weakly-Supervised Contrastive Pre-training.} arXiv:2212.03533. \url{https://arxiv.org/abs/2212.03533}

\balance
\bibitem{r53}
Zhengchao Wang, Yitao Hu, Zhuxuan Chang, Jianing Ye, Guotao Yang, Tianhao Lai, Jiazheng Yu, Zhixin Zhao, Liang Zheng, Deng Youpeng, Sheng Chen, and Keqiu Li. 2026. \href{https://doi.org/10.18653/2026.findings-emnlp.335}{RAGPulse: A Real-World RAG Workload Capturing Authentic Temporal Reuse Patterns for Efficient Serving.} In \emph{Findings of the Association for Computational Linguistics: EMNLP 2026}. Association for Computational Linguistics, Budapest, Hungary, 7065--7076. \href{https://doi.org/10.18653/2026.findings-emnlp.335}{\nolinkurl{doi:10.18653/2026.findings-emnlp.335}}

\bibitem{r54}
Yuming Xu, Hengyu Liang, Jin Li, Shuotao Xu, Qi Chen, Qianxi Zhang, Cheng Li, Ziyue Yang, Fan Yang, Yuqing Yang, Peng Cheng, and Mao Yang. 2023. \href{https://doi.org/10.1145/3600006.3613166}{SPFresh: Incremental In-Place Update for Billion-Scale Vector Search.} In \emph{Proceedings of the 29th Symposium on Operating Systems Principles (SOSP '23)}. Association for Computing Machinery, New York, NY, USA, 545--561. \href{https://doi.org/10.1145/3600006.3613166}{\nolinkurl{doi:10.1145/3600006.3613166}}

\bibitem{r55}
Eugene Yang, Andrew Yates, Dawn Lawrie, James Mayfield, and Trevor Adriaanse. 2026. \href{https://doi.org/10.1007/978-3-032-21321-1_60}{RoutIR: Fast Serving of Retrieval Pipelines for Retrieval-Augmented Generation.} In \emph{Advances in Information Retrieval (ECIR 2026, Part IV, Lecture Notes in Computer Science, Vol. 16486)}. Springer, Cham, Switzerland, 578--593. \href{https://doi.org/10.1007/978-3-032-21321-1_60}{\nolinkurl{doi:10.1007/978-3-032-21321-1_60}}

\bibitem{r56}
Zhilin Yang, Peng Qi, Saizheng Zhang, Yoshua Bengio, William Cohen, Ruslan Salakhutdinov, and Christopher D. Manning. 2018. \href{https://doi.org/10.18653/v1/D18-1259}{HotpotQA: A Dataset for Diverse, Explainable Multi-hop Question Answering.} In \emph{Proceedings of the 2018 Conference on Empirical Methods in Natural Language Processing}. Association for Computational Linguistics, Brussels, Belgium, 2369--2380. \href{https://doi.org/10.18653/v1/D18-1259}{\nolinkurl{doi:10.18653/v1/D18-1259}}

\bibitem{r57}
Jiayi Yao, Hanchen Li, Yuhan Liu, Siddhant Ray, Yihua Cheng, Qizheng Zhang, Kuntai Du, Shan Lu, and Junchen Jiang. 2025. \href{https://doi.org/10.1145/3689031.3696098}{CacheBlend: Fast Large Language Model Serving for RAG with Cached Knowledge Fusion.} In \emph{Proceedings of the Twentieth European Conference on Computer Systems (EuroSys '25)}. Association for Computing Machinery, New York, NY, USA, 94--109. \href{https://doi.org/10.1145/3689031.3696098}{\nolinkurl{doi:10.1145/3689031.3696098}}

\bibitem{r58}
Gyeong-In Yu, Joo Seong Jeong, Geon-Woo Kim, Soojeong Kim, and Byung-Gon Chun. 2022. \href{https://www.usenix.org/conference/osdi22/presentation/yu}{Orca: A Distributed Serving System for Transformer-Based Generative Models.} In \emph{16th USENIX Symposium on Operating Systems Design and Implementation (OSDI 22)}. USENIX Association, 521--538. \url{https://www.usenix.org/conference/osdi22/presentation/yu}

\bibitem{r59}
Wei Zhang, Zhiyu Wu, Yi Mu, Rui Ning, Banruo Liu, Nikhil Sarda, Myungjin Lee, and Fan Lai. 2026. \href{https://www.usenix.org/conference/nsdi26/presentation/zhang-wei}{JITServe: SLO-aware LLM Serving with Imprecise Request Information.} In \emph{23rd USENIX Symposium on Networked Systems Design and Implementation (NSDI 26)}. USENIX Association, 825--848. \url{https://www.usenix.org/conference/nsdi26/presentation/zhang-wei}

\bibitem{r60}
Yinmin Zhong, Shengyu Liu, Junda Chen, Jianbo Hu, Yibo Zhu, Xuanzhe Liu, Xin Jin, and Hao Zhang. 2024. \href{https://www.usenix.org/conference/osdi24/presentation/zhong-yinmin}{DistServe: Disaggregating Prefill and Decoding for Goodput-optimized Large Language Model Serving.} In \emph{18th USENIX Symposium on Operating Systems Design and Implementation (OSDI 24)}. USENIX Association, 193--210. \url{https://www.usenix.org/conference/osdi24/presentation/zhong-yinmin}

\end{thebibliography}
\end{document}